\UseRawInputEncoding
\let\aasKernelLabel\label
\AddToHook{package/nameref/before}{\let\label\aasKernelLabel}
\documentclass{aastex701}
\usepackage{tikz}
\usepackage{graphicx}
\usepackage{amsmath}
\usepackage{booktabs}
\usepackage{multirow}
\usetikzlibrary{positioning, arrows.meta, decorations.pathreplacing, calc}

\begin{document}

\title{Stellar Rotation in Open Clusters: Exploring Rotational Properties in 20 Clusters with Different Ages and Metallicities}


\author[0009-0003-2110-2049]{Ahmet Usta}
\affiliation{Department of Astronomy and Space Sciences, Science Faculty, Erciyes University, TR-38039, Kayseri, Turkiye}
\email{4011730072@erciyes.edu.tr}

\author[0000-0001-9198-2289]{Cenk Kayhan}
\affiliation{Scientific Research Projects Coordination Unit, Kayseri University, TR-38280 Kayseri, Turkiye}
\email{cenkkayhan@kayseri.edu.tr}

\author[0000-0003-1787-7418]{Inci Akkaya-Oralhan}
\altaffiliation{Corresponding author. E-mail: iakkaya@erciyes.edu.tr}
\affiliation{Department of Astronomy and Space Sciences, Science Faculty, Erciyes University, TR-38039, Kayseri, Turkiye}
\affiliation{Erciyes University, Astronomy and Space Sciences Observatory Application and Research Center (UZAYBIMER), 38039 Kayseri, Turkiye}
\email{iakkaya@erciyes.edu.tr}

\begin{abstract}
Open clusters (OCs) provide powerful benchmarks for investigating stellar 
rotation and its dependence on both age and chemical composition. In this 
study, we present a systematic analysis of the rotational properties of 20 OCs 
spanning a wide range of ages ($\sim 4$~Myr to 2.5~Gyr) and metallicities 
($-0.47 \le \mathrm{[Fe/H]} \le +0.14$~dex). This analysis combines 
spectroscopic projected rotational velocities ($v\sin i$; Gold Group, 
834 stars) with equatorial velocities ($V_{\rm eq}$; 
Silver Group, 993 stars) derived from photometric rotation 
periods ($P_{\rm rot}$). Cross-validation against four benchmark clusters 
having both diagnostics (Blanco~1, the Hyades, the Pleiades, and Praesepe) 
confirms that the photometric $V_{\rm eq}$ scale is statistically consistent 
with spectroscopic $v\sin i$ measurements once geometric $\sin i$ projection 
($\langle\sin i\rangle = \pi/4$) and observational uncertainties are accounted 
for. Across the sample, stellar age is the dominant parameter governing 
rotational evolution: the broad velocity dispersion observed in young 
clusters ($\sim 5$--20~Myr) progressively converges onto tight, mass-dependent 
slow-rotator sequences by intermediate and older ages ($\sim 0.1$--2.5~Gyr). 
Using a fixed-color regression and Monte Carlo uncertainty analysis of 
F/G dwarfs ($0.75 \le (G_{\rm BP}-G_{\rm RP})_0 \le 1.05$~mag), we find 
no dependence of the observed stellar rotational properties on metallicity 
within the uncertainties.
Thus, within the metallicity baseline and $\sim 0.1$~dex abundance 
uncertainties of the current cluster sample, age-dependent magnetic braking 
and structural transitions across the Kraft break dominate over any 
detectable secondary metallicity trend.
\end{abstract}

\keywords{\uat{Stellar Rotation}{251} -- \uat{Open Star Clusters}{1736} -- \uat{Stellar Astrophysics}{1868}}

\section{Introduction}

Stars are the fundamental 
constituents of the universe, and their detailed 
investigation is essential for understanding cosmic 
evolution. In this context, open star clusters 
(OCs) serve as ideal laboratory environments for 
studying stellar physics, as co-eval member stars formed 
from the same parental molecular cloud share essentially 
identical ages, chemical compositions, and distances. 
Such clusters provide fundamental 
constraints on star formation conditions and offer 
a unique opportunity to investigate the mechanisms 
governing stellar rotational evolution 
\citep{2003ARA&A..41...57L, 2010ARA&A..48..581S, 
2016MNRAS.460L..20B}. The fact that stars with the 
same age and chemical composition can exhibit 
different rotational profiles allows the role of 
rotation to be directly observed.

The evolution of a star is primarily governed by its mass, chemical 
composition, and rotational velocity. Among these parameters, rotation 
plays a key role in shaping the internal structure, evolutionary 
pathways, and surface properties of stars. Rotation modifies 
stellar structure through angular-momentum transport, rotational mixing, 
and gravity-darkening effects, thereby altering both main-sequence (MS)
lifetimes and the observed positions of rotating stars in 
color--magnitude diagrams (CMDs) 
\citep{1924MNRAS..84..665V,2000AAA...361..101M,2018ApJ...863...67G}. 
These effects are widely considered important contributors to the 
extended main-sequence turn-off (eMSTO) phenomenon observed in young 
and intermediate-age stellar populations 
\citep{2016MNRAS.460L..20B, 2018ApJ...869..139C, 2024MNRAS.532.1547C, 2025ApJ...989..123M, 2025AAA...698A..27L, 2026ApJ..1002..103R}. 
However, MS broadening is not uniquely attributable to rotation. 
Unresolved binary systems can also contribute a secondary sequence above the 
single-star main sequence
\citep{1998MNRAS.300..977H,2025PASP..137f4202A}. However, distinguishing rotationally induced CMD broadening from the effects of unresolved multiplicity remains an important challenge when interpreting eMSTO-like morphology.
In this study, we address this 
degeneracy explicitly by comparing the observed cluster CMDs with 
both single-star isochrones and the corresponding $q=1$ equal-mass 
binary sequences.

Stellar rotational evolution is primarily driven by early magnetic coupling with 
protostellar disks, often termed ``disk-locking'' 
\citep{2001MNRAS.321...57L, 2005ApJ...633..967H, 2025ApJ...979...29B}---followed by the continuous 
loss of angular momentum through magnetized stellar 
winds during the main sequence 
\citep{1987ApJ...318..337S, 1988ApJ...333..236K, 1991ApJ...376..204M}. 
Furthermore, the role of disk-locking in stellar rotational evolution and its direct relation to the eMSTO and split main-sequence phenomena have been discussed by \citet{2020MNRAS.495.1978B}.
This systematic, age-dependent spin-down forms the physical foundation 
of gyrochronology, where rotational velocity serves 
as a reliable proxy for stellar age 
\citep{2003ApJ...586..464B, 2010ApJ...722..222B, 
2016ApJ...823...16B, 2019AAA...622A.110J, 
2022ApJ...938..118D, 2023AJ....166...14B}. 
However, the practical 
application and refinement of these relations 
across diverse stellar environments necessitate 
large-scale, high-quality observational datasets. 
In recent years, the high-precision photometric 
data provided by the \textit{Gaia} mission have 
enabled reliable reconstruction of rotational 
sequences in OCs. The transition 
between disk-locking and magnetic braking remains 
poorly constrained, particularly due to its strong 
dependence on stellar mass, as the efficiency of 
angular momentum loss differs significantly between 
low- and high-mass stars. Moreover, the currently available 
calibration clusters provide only limited coverage of this 
transitional regime. The low-mass stars in the \textit{Kepler}-field cluster NGC~6811 
($\sim$1~Gyr) and in NGC~752 ($\sim$1.4~Gyr) rotate faster than 
expected from a common age dependence, which has been interpreted 
as a temporary epoch of stalled spin-down whose duration 
increases toward lower masses \citep{2018ApJ...862...33A, 
2019ApJ...879...49C, 2020ApJ...904..140C}.

OCs can be broadly classified 
according to their ages, enabling the investigation 
of rotational evolution across different 
evolutionary stages. In young OCs, solar-type stars typically exhibit a dichotomy, forming two well-defined rotational sequences: fast rotators (rotation period $P_{\text{rot}} \leq 2$~days) and slow rotators ($P_{\text{rot}} \geq 3$~days) \citep{2015ApJ...799..193S}. The angular momentum 
loss of slow rotators follows the Skumanich law 
\citep{1972ApJ...171..565S}, whereas fast rotators 
deviate significantly from 
this relation \citep{2018ApJ...863...67G, 
2020AAA...636A..76S}. This deviation arises because 
the magnetic field strength saturates at high 
rotation rates, causing the efficiency of magnetic 
braking to decline \citep{2003ApJ...586..464B, 
2015ApJ...799..193S}. As a 
prominent example, direct 
observational evidence supporting this magnetic 
saturation framework was recently provided by 
\citet{2025ApJ...991..165C}, who identified a ``pile-up'' 
of stars in NGC~6819.

This behavior, in which rotation rates converge toward a 
characteristic period, suggests that rotational 
spin-down becomes less efficient as stars approach a 
critical Rossby number ($Ro = P_{\rm rot} / \tau_c$, 
where $\tau_c$ is the convective turnover time). Such a 
regime is commonly associated with a transition in 
angular-momentum loss efficiency and has been discussed 
in the context of magnetic braking and rotational 
evolution in solar-type stars \citep{2009AAARv..17..251S, 2015ApJ...799..193S}. In this context, comparative analyses of 
clusters with varying ages and metallicities are crucial 
for calibrating gyrochronology and testing the physical 
origins of the eMSTO phenomenon. Evidence from Galactic 
OCs suggests that rotational evolution is not universal 
and may depend on metallicity. For instance, 
rotationally induced mixing significantly enhances the 
surface CNO abundances in hot stars, a process that 
correlates with rotation rate and decreases with 
metallicity \citep{2021AAA...646A..48D, 2024MNRAS.527.6211R}.

Within OCs, peculiar stellar populations such as blue stragglers also provide key insights into rotational dynamics. \cite{2013ApJ...763..126S} and \cite{2024AAA...686A.215L} suggested that these stars likely result from binary mergers or mass transfer, and their high rotation rates provide valuable constraints on their evolutionary status. Recent studies have also linked the extended red clump feature with eMSTOs, implying that both phenomena are connected through rotation-induced internal mixing \citep{2014ApJ...797...35G,2020AAA...640A..32K}. Comparisons of mixing models using clusters like NGC~419 and NGC~1817 suggest that weak to moderate mixing scenarios best match the observed morphology of these features \citep{2021AAA...646A..48D,10.1093/mnras/staf1587}.

In this study, we investigate stellar rotation in 20 OCs 
spanning a wide parameter space in age ($\sim$5~Myr to 2.5~Gyr) 
and literature metallicity ($-0.47 \le [\mathrm{Fe/H}] \le +0.14$~dex); 
however, as governed by the availability of high-precision 
rotational data 
(Table~\ref{tab:cluster_properties}). While stellar rotation 
has been extensively studied, a persistent challenge remains 
in reconciling distinct observational diagnostics---particularly 
spectroscopic projected velocities ($v \sin i$) and photometric 
rotation periods ($P_{\rm rot}$)---which are often treated 
independently in the literature. Our study directly addresses 
this limitation by establishing a unified statistical framework 
that links these two diagnostics within a single, self-consistent 
analysis. By reconstructing equatorial velocities ($V_{\rm eq}$) 
from photometric $P_{\rm rot}$ and comparing them with 
spectroscopic measurements, we bridge the gap between velocity- 
and period-based approaches across a diverse sample of OCs.

The plan of this paper is organized as 
follows. In Section~\ref{sec:2}, we describe the 
datasets and outline the methodology used to derive 
stellar rotational properties. In 
Section~\ref{sec:3}, we present our main results 
and compare them with those from the literature. 
Finally, in Section~\ref{sec:conc}, we summarize our 
conclusions and provide a general assessment of the 
implications of our results.

\begin{table*}[htbp]
\centering
\caption{Fundamental properties and extinction parameters for the 20 OCs analyzed in this study. The $A_V$ values are adopted from the \citet{2019ApJ...877..116W} extinction law. For Gold Group stars, proper motion membership criteria (mean $\overline{\mu}_{\alpha^*}$, $\overline{\mu}_{\delta}$, and tolerance radius $d_{\mu}^{\rm tol}$) are provided in Table~2.}
\label{tab:cluster_properties}
\begin{tabular}{lcccccc}
\hline\hline
\noalign{\smallskip}
Cluster & Group & Age & [Fe/H] & $A_V$ & Stars & References \\
 & & (Myr) & (dex) & (mag) & (G/S) & \\
\noalign{\smallskip}
\hline
\noalign{\smallskip}
ASCC 123     & Gold   & $130 \pm 15$     & $+0.14 \pm 0.04$  & $0.03$ & 7/--    & \parbox[t]{0.30\textwidth}{\raggedright \citet{2023MNRAS.522.4894F}} \\
Blanco 1     & G+S    & $115 \pm 10$     & $+0.00 \pm 0.03$  & $0.03$ & 140/76  & \parbox[t]{0.30\textwidth}{\raggedright \citet{2008AAA...485...95M}; \citet{2020MNRAS.492.1008G}} \\
Chamaeleon I & Gold   & $5 \pm 1$        & $-0.08 \pm 0.04$  & $1.00$ & 37/--   & \parbox[t]{0.30\textwidth}{\raggedright \citet{2015AA...575A...4F}} \\
$\gamma$ Vel & Gold   & $7.5 \pm 2.5$    & $-0.057 \pm 0.018$& $0.12$ & 133/--  & \parbox[t]{0.30\textwidth}{\raggedright \citet{2015AA...575A...4F}} \\
Hyades       & G+S    & $625 \pm 50$     & $+0.14 \pm 0.01$  & $0.01$ & 11/32   & \parbox[t]{0.30\textwidth}{\raggedright \citet{1960MNRAS.121..503T}; \citet{2010AA...523A..71G}; \citet{2022ApJ...931...45N}} \\
IC 2391      & Gold   & $50 \pm 5$       & $-0.01 \pm 0.01$  & $0.03$ & 15/--   & \parbox[t]{0.30\textwidth}{\raggedright \citet{1974PASP...86..940L}; \citet{2009MNRAS.399..888M}} \\
NGC 2264     & Silver & $5 \pm 2$        & $-0.15 \pm 0.05$  & $0.45$ & --/29   & \parbox[t]{0.30\textwidth}{\raggedright \citet{2019MNRAS.487.2937O}} \\
NGC 2281     & Silver & $435 \pm 50$     & $+0.00 \pm 0.01$  & $0.34$ & --/70   & \parbox[t]{0.30\textwidth}{\raggedright \citet{2023AA...674A.152F}} \\
NGC 2355     & Gold   & $1000 \pm 100$   & $-0.09 \pm 0.05$  & $0.38$ & 39/--   & \parbox[t]{0.30\textwidth}{\raggedright \citet{2024MNRAS.532.1212M}} \\
NGC 2422     & Gold   & $74 \pm 6$       & $-0.05 \pm 0.02$  & $0.21$ & 44/--   & \parbox[t]{0.30\textwidth}{\raggedright \citet{2022APJ...938...42H}} \\
NGC 2423     & Gold   & $750 \pm 80$     & $+0.14 \pm 0.09$  & $0.31$ & 27/--   & \parbox[t]{0.30\textwidth}{\raggedright \citet{2024APJ...968...22B}} \\
NGC 3532     & Silver & $300 \pm 30$     & $-0.07 \pm 0.10$  & $0.12$ & --/214  & \parbox[t]{0.30\textwidth}{\raggedright \citet{2021AA...652A..60F}} \\
NGC 3766     & Silver & $20 \pm 5$       & $-0.47 \pm 0.08$  & $0.50$ & --/54   & \parbox[t]{0.30\textwidth}{\raggedright \citet{2013AAA...554A.108M}} \\
NGC 6067     & Gold   & $126 \pm 14$     & $-0.11 \pm 0.02$  & $1.12$ & 37/--   & \parbox[t]{0.30\textwidth}{\raggedright \citet{2025ApJ...989..123M}} \\
NGC 6811     & Silver & $1000 \pm 100$   & $+0.00 \pm 0.04$  & $0.15$ & --/87   & \parbox[t]{0.30\textwidth}{\raggedright \citet{Santos2025NGC6811}} \\
NGC 6819     & Silver & $2500 \pm 200$   & $+0.00 \pm 0.04$  & $0.40$ & --/17   & \parbox[t]{0.30\textwidth}{\raggedright \citet{2025arXiv251002255S}} \\
Pleiades     & G+S    & $130 \pm 20$     & $-0.05 \pm 0.18$  & $0.12$ & 132/57  & \parbox[t]{0.30\textwidth}{\raggedright \citet{2018AA...613A..63B}; \citet{2020ApJ...901...91T}} \\
Praesepe     & G+S    & $750 \pm 150$    & $+0.14 \pm 0.17$  & $0.08$ & 182/357 & \parbox[t]{0.30\textwidth}{\raggedright \citet{2019MNRAS.483.1125J}; \citet{Rampalli_2021}; \citet{2022ApJ...931...45N}} \\
Ursa Major   & Gold   & $500 \pm 100$    & $-0.082 \pm 0.021$& $0.00$ & 21/--   & \parbox[t]{0.30\textwidth}{\raggedright \citet{2005AA...442..563M}} \\
$\zeta$ Persei & Gold   & $6 \pm 3$        & $-0.10 \pm 0.06$  & $1.00$ & 9/--    & \parbox[t]{0.30\textwidth}{\raggedright \citet{1960MNRAS.121..503T}} \\
\noalign{\smallskip}
\hline
\end{tabular}
\tablecomments{G+S = Gold+Silver. The ``Stars (G/S)'' column lists the number of stars contributing to the Gold ($v\sin i$) and Silver ($P_{\rm rot}$) analyses, respectively. Uncertainties represent standard errors ($1\sigma$) or literature dispersions.}
\end{table*}

\begin{deluxetable}{l rrr}
\tablecaption{Proper motion membership criteria adopted 
for the Gold Group stars. Mean proper motion centers 
($\overline{\mu}_{\alpha^*}$, $\overline{\mu}_{\delta}$) 
are taken from the literature and are consistent with 
the \textit{Gaia}~DR3 reference frame. The tolerance 
radius $d_{\mu}^{\rm tol}$ defines the maximum vectorial 
distance in proper motion space for cluster membership 
acceptance. \label{tab:pm_criteria}}
\tablewidth{0pt}
\tablehead{
\colhead{Cluster} & 
\colhead{$\overline{\mu}_{\alpha^*}$} & 
\colhead{$\overline{\mu}_{\delta}$} & 
\colhead{$d_{\mu}^{\rm tol}$} \\
\colhead{} & 
\colhead{(mas\,yr$^{-1}$)} & 
\colhead{(mas\,yr$^{-1}$)} & 
\colhead{(mas\,yr$^{-1}$)}
}
\startdata
ASCC 123     &  $-1.54$  &  $-0.98$  & 2.0 \\
Blanco 1     & $+18.70$  &  $-2.70$  & 3.0 \\
Chamaeleon I & $-10.00$  &  $-0.50$  & 4.0 \\
$\gamma$ Vel &  $-6.50$  &  $+9.50$  & 3.0 \\
Hyades       & $+101.00$ & $-28.50$  & 5.0 \\
IC 2391      & $-25.00$  & $+14.50$  & 3.0 \\
NGC 2355     &  $-1.00$  &  $-2.00$  & 2.0 \\
NGC 2422     &  $-7.10$  &  $+1.00$  & 3.0 \\
NGC 2423     &  $-1.80$  &  $-2.10$  & 3.0 \\
NGC 6067     &  $-2.00$  &  $-4.00$  & 2.0 \\
Pleiades     & $+20.00$  & $-45.50$  & 4.0 \\
Praesepe     & $-36.00$  & $-12.90$  & 3.0 \\
Ursa Major   & $+14.90$  &  $-8.20$  & 5.0 \\
$\zeta$ Persei &  $+4.00$  &  $-6.50$  & 2.0 \\
\enddata
\end{deluxetable}

\section{Data and Method} \label{sec:2}

This study utilizes a comprehensive dataset of 20 
OCs, integrating high-precision astrometry and 
photometry from \textit{Gaia} Data Release 3 (DR3) 
\citep{2023A&A...674A..34G} with rotational 
parameters compiled from extensive spectroscopic 
and photometric surveys. For cluster membership 
analysis and the determination of fundamental 
stellar parameters, we employed \textit{Gaia} DR3 
proper motions, parallaxes, and $G, G_{\rm BP}, 
G_{\rm RP}$ magnitudes. The rotational 
data---consisting of $v \sin i$ and 
$P_{\rm rot}$---were taken from literature 
\citep[e.g.,][]{2015AA...575A...4F, 
2024MNRAS.532.1212M, 2024MNRAS.532.1547C}. Based 
on the available rotational diagnostic for each 
cluster, the sample is categorized into 10 clusters with Gold Group spectroscopic measurements ($v\sin i$), 6 clusters with Silver Group photometric period measurements ($P_{\rm rot}$), and 4 Gold+Silver (G+S) clusters 
possessing both diagnostics 
(Table~\ref{tab:cluster_properties}). This systematic 
classification ensures that rotational evolution is 
investigated using the most reliable parameters 
available for using isochrones.

The total sample covers a broad parameter space, 
with ages ranging from $\sim$5~Myr to 2.5~Gyr 
and metallicities spanning from 
$-0.47 \leq [\mathrm{Fe/H}] \leq +0.14$~dex. However, 19 of the 20 
clusters are concentrated within a narrower range 
of $-0.15 \leq [\mathrm{Fe/H}] \leq +0.14$~dex. 
Detailed properties of the clusters, including their 
ages, metallicities, literature sources for rotational 
data, and group classifications, are summarized in 
Table~\ref{tab:cluster_properties}. For Gold 
and G+S clusters, the adopted mean proper motion 
centers and cluster-specific tolerance radii 
($d_{\mu}^{\rm tol}$) used in the membership 
analysis are additionally provided in 
Table~\ref{tab:pm_criteria}. The relatively smaller 
number of stars in the Gold Group (834 stars 
across 14 clusters, compared to 993 stars across 
10 clusters in the Silver Group) arises from the 
observational difficulty of obtaining $v \sin i$ 
compared to $P_{\rm rot}$. Nevertheless, the 
four G+S clusters---Blanco~1, Hyades, Pleiades, and 
Praesepe---each featuring stars with both $P_{\rm rot}$ 
and $v \sin i$ data---enable a direct 
cross-validation between the two observational 
approaches.

\subsection{Gold Group} \label{sec:gold_group}

The Gold Group analysis comprises 14 clusters (10 Gold and 4 G+S systems) spanning ages between $\sim$5~Myr and 1~Gyr, with metallicities in the range $-0.11 \le [\mathrm{Fe/H}] \le +0.14$~dex. This group contains well-studied systems such as the Pleiades, NGC~2423, and Praesepe, with stellar counts ranging from 7 to 182 stars per cluster. The rotational analysis is based on the relationship between the projected rotational velocity ($v \sin i$) and the intrinsic color index $(G_{\rm BP} - G_{\rm RP})_0$.

To ensure a homogeneous and high-precision sample, all 
spectroscopic sources were cross-matched with 
\textit{Gaia}~DR3 using a positional search radius of 
2~arcsec. For each star, the nearest 
\textit{Gaia}~DR3 counterpart was identified by 
minimizing the angular separation within the 
\texttt{gaiadr3.gaia\_source} table. Membership 
confirmation was then performed in two steps. First, each 
star was cross-checked against the SIMBAD database to 
verify its reported association with the target cluster 
in the literature. Second, an astrometric proper motion 
criterion was applied: the vectorial distance in proper 
motion space, $d_{\mu} = \sqrt{(\mu_{\alpha^*} - 
\overline{\mu}_{\alpha^*})^{2} + (\mu_{\delta} - 
\overline{\mu}_{\delta})^{2}}$, was required to fall 
within the cluster-specific tolerance radius 
($d_{\mu} \le d_{\mu}^{\rm tol}$) listed in 
Table~\ref{tab:pm_criteria}. Only stars satisfying 
both the SIMBAD membership and proper motion 
criteria were retained for the rotational analysis.

\begin{figure}[htbp]
  \centering
\includegraphics[width=0.9\textwidth]{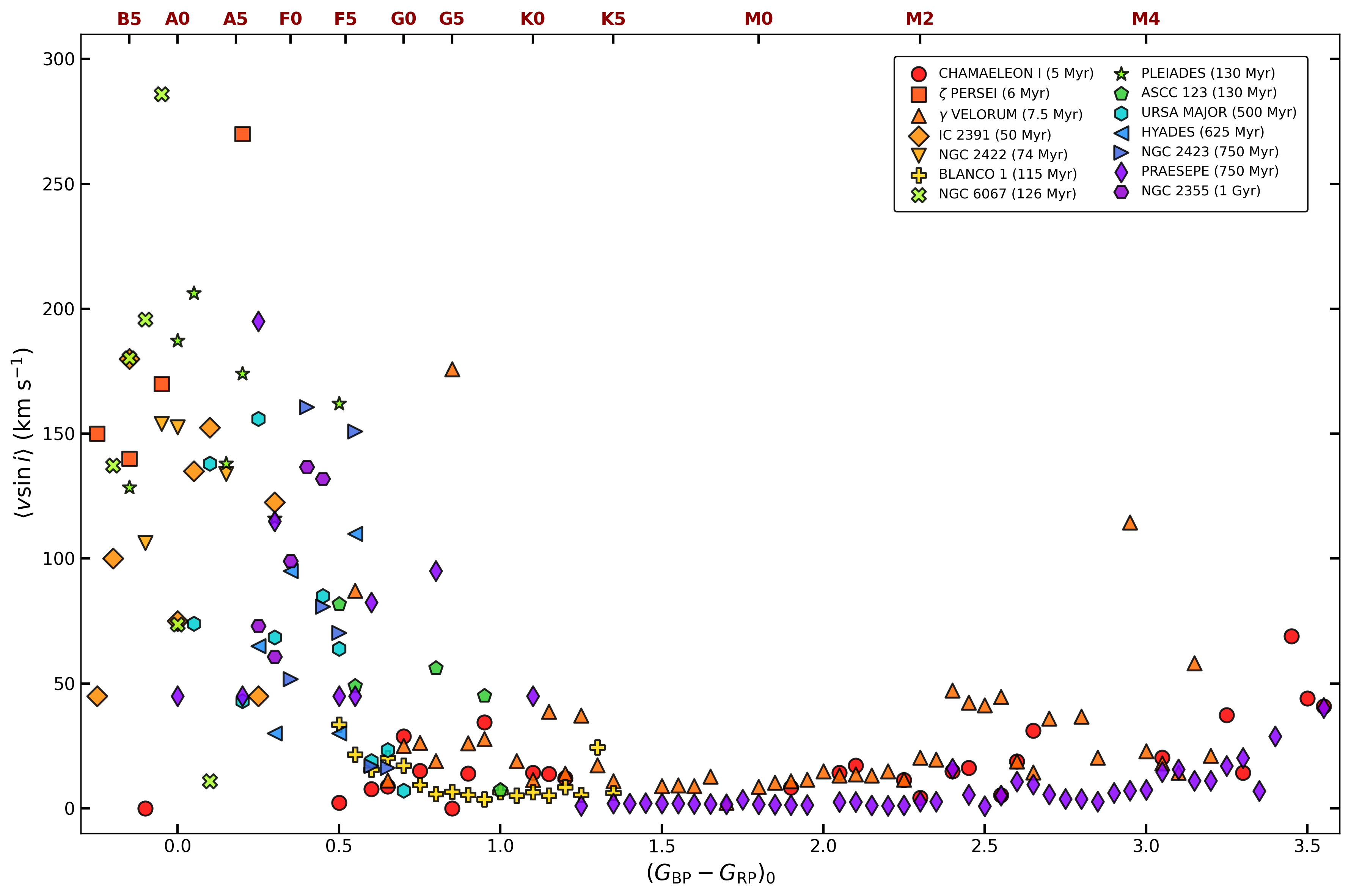}
 \caption{Projected rotational velocity ($v \sin i$) versus de-reddened $(G_{\rm BP}-G_{\rm RP})_0$ color diagram for the 14 clusters in the Gold Group (10 Gold and 4 G+S systems). The top axis indicates an approximate main-sequence spectral-type scale based on the empirical dwarf calibration of \citet{2013ApJS..208....9P}. Each symbol and color combination represents a distinct cluster, ordered by increasing age.}
  \label{toplualtin}
\end{figure}

The photometric data were corrected for interstellar 
extinction using literature-based $A_V$ values adopted 
individually for each cluster (Table~\ref{tab:cluster_properties}) 
following the extinction law of \citet{2019ApJ...877..116W}. 
We note that the $v \sin i$ measurements compiled for the 
Gold Group are drawn from multiple literature sources 
employing different instruments and reduction pipelines. 
Since the analysis relies on median velocity distributions 
rather than individual stellar values, potential inter-source 
systematic offsets are not expected to significantly affect 
the results. For each cluster, individual $v \sin i$ 
versus $(G_{\rm BP} - G_{\rm RP})_0$ diagrams were 
constructed to examine the distribution of stellar 
rotational velocity. However, spectroscopic samples can be 
intrinsically affected by unresolved spectroscopic binaries, 
a systematic effect that artificially broadens spectral 
absorption features and is further addressed in 
Section~\ref{sec:3}. These distributions were subsequently 
integrated into a unified framework for the comparative 
analysis. Figure~\ref{toplualtin} displays the combined 
distribution of all clusters in the Gold Group, illustrating 
the relationship between $v \sin i$ and reddening-corrected 
color indices $(G_{\rm BP} - G_{\rm RP})_0$. To 
establish an empirical spectral types, we used to standard MS spectral types 
using the empirical calibration table of 
\citet{2013ApJS..208....9P} (updated version 2022.04.16)\footnote{\url{http://www.pas.rochester.edu/~emamajek/EEM_dwarf_UBVIJHK_colors_Teff.txt}}, 
matching the intrinsic $(G_{\rm BP} - G_{\rm RP})_0$ colors 
and absolute \textit{Gaia} $M_G$ magnitudes. This provides a 
methodological overview of the rotational velocity envelopes 
across the sampled age range.Because the Gold Group spans both pre-main-sequence (PMS) stars in the youngest clusters ($\sim 5$--$7.5$~Myr) and stars evolving near the main-sequence turn-off (MSTO) at older ages ($\sim 0.5$--$1$~Gyr), a single dwarf color--magnitude relation cannot map $(G_{\rm BP}-G_{\rm RP})_{0}$ uniquely onto stellar mass or evolutionary state across all clusters. The top axis in Figure~\ref{toplualtin} therefore serves as an approximate main-sequence reference scale rather than an exact star-by-star spectral classification.

\subsection{Silver Group} \label{sec:silver_group}

The Silver Group sample consists of stars within 
clusters covering a broad temporal and chemical range, 
with ages from 5~Myr to 2.5~Gyr and metallicities 
spanning $-0.47 \le [\mathrm{Fe/H}] \le +0.14$~dex. This 
group includes key systems such as Blanco~1, NGC~3532, 
and the Hyades, where rotational diagnostics are based on 
$P_{\rm rot}$ rather than direct spectroscopic 
measurements. For these clusters, $V_{\rm eq}$ values 
were derived from reported periods by estimating the 
necessary astrophysical parameters for each star. This 
methodology facilitates a projection-independent 
characterization of stellar rotation, providing a 
valuable sample for testing gyrochronology relations, 
particularly in solar-type stars.

Unlike the Gold Group the derivation of $V_{\rm eq}$ for the Silver Group requires a dedicated, cluster-wide membership and parameter extraction pipeline. To this end, we implemented a multistep procedure to identify cluster members and derive their physical parameters. Candidate members were cross-matched with \textit{Gaia}~DR3 to obtain high-precision astrometric and photometric data, from which $V_{\rm eq}$ values were computed using stellar radii ($R$) derived from luminosities and effective temperatures. This derivation pipeline was empirically evaluated using the Praesepe cluster---which contains stars with both $v \sin i$ and $P_{\rm rot}$ data---to confirm statistical consistency between spectroscopic and photometric diagnostics. The workflow integrates high-precision astrometric filtering with physical parameter estimation through the following systematic steps:

\begin{figure*}[htbp]
\centering
\includegraphics[width=\textwidth]{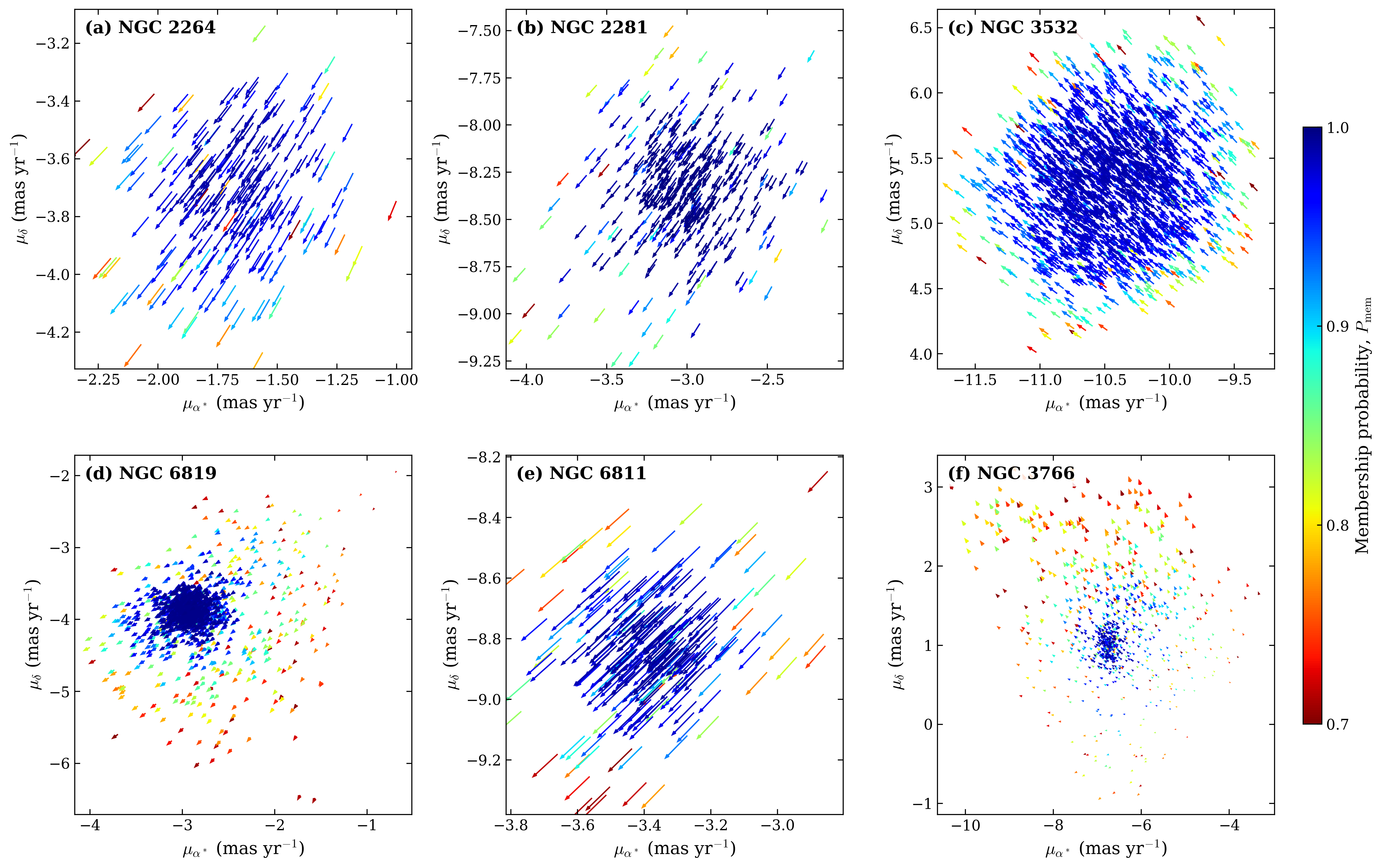}
\caption{Membership analysis for the six Silver Group clusters:
(a) NGC~2264, (b) NGC~2281, (c) NGC~3532,
(d) NGC~6819, (e) NGC~6811, and (f) NGC~3766.
Each panel shows the Vector Point Diagram (VPD) in proper-motion space
($\mu_{\alpha^*} \equiv \mu_{\alpha}\cos\delta$, $\mu_{\delta}$) for
the high-confidence members ($P_{\rm mem}\geq0.7$). Arrows point along
the proper-motion vector of each star, with a display-only length
scale. The color bar, common to all panels, gives the membership
probability $P_{\rm mem}$.}
\label{fig:silver_group_pm}
\end{figure*}

\begin{enumerate}
\item Membership Analysis: For each cluster, 
astrometric data from \textit{Gaia}~DR3 
\citep{2023A&A...674A..34G} were used to perform 
a membership analysis based on spatial coordinates and 
proper motion information. The statistical 
\texttt{pyUPMASK} algorithm \citep{2021ascl.soft01016P}, 
a Python implementation of the \texttt{UPMASK} 
(Unsupervised Photometric Membership Assignment in 
Stellar Clusters) method, was used to determine the 
membership probabilities. In this approach, stars are 
first mapped in a multidimensional parameter space 
($\alpha, \delta, \mu_{\alpha^*}, \mu_{\delta}, \varpi$). The distribution of each 
subgroup was modeled using a Gaussian Mixture Model (GMM) 
to assess its statistical significance relative to the 
field population. Groups with significant overdensities 
were identified as probable members. The procedure was 
iterated multiple times to optimize the characteristic 
parallax and proper motion distributions of the cluster. 
The resulting distribution of cluster members in proper 
motion space, along with color-coded membership 
probabilities for the six Silver Group-only clusters, 
is illustrated in Figure~\ref{fig:silver_group_pm}. Each 
star was assigned a probability value between 0 and 1, 
and those with $P_{\rm mem} \ge 0.7$ were classified as 
high-confidence members of the group.

Compared to traditional sigma-clipping or purely 
astrometric selection methods, this probabilistic 
approach reduces systematic biases and statistically 
minimizes background contamination 
\citep{AkkayaOralhan2024, 2025PASP..137f4202A}. The 
resulting membership probability histograms for the 
six Silver Group-only clusters are displayed in 
Figure~\ref{fig:silver_group_histograms}, where the 
vertical red dash-dotted line explicitly marks 
the threshold of $P_{\rm mem} \ge 0.7$ adopted to 
identify high-confidence members.

\begin{figure*}[htbp]
\centering
\includegraphics[width=\textwidth]
{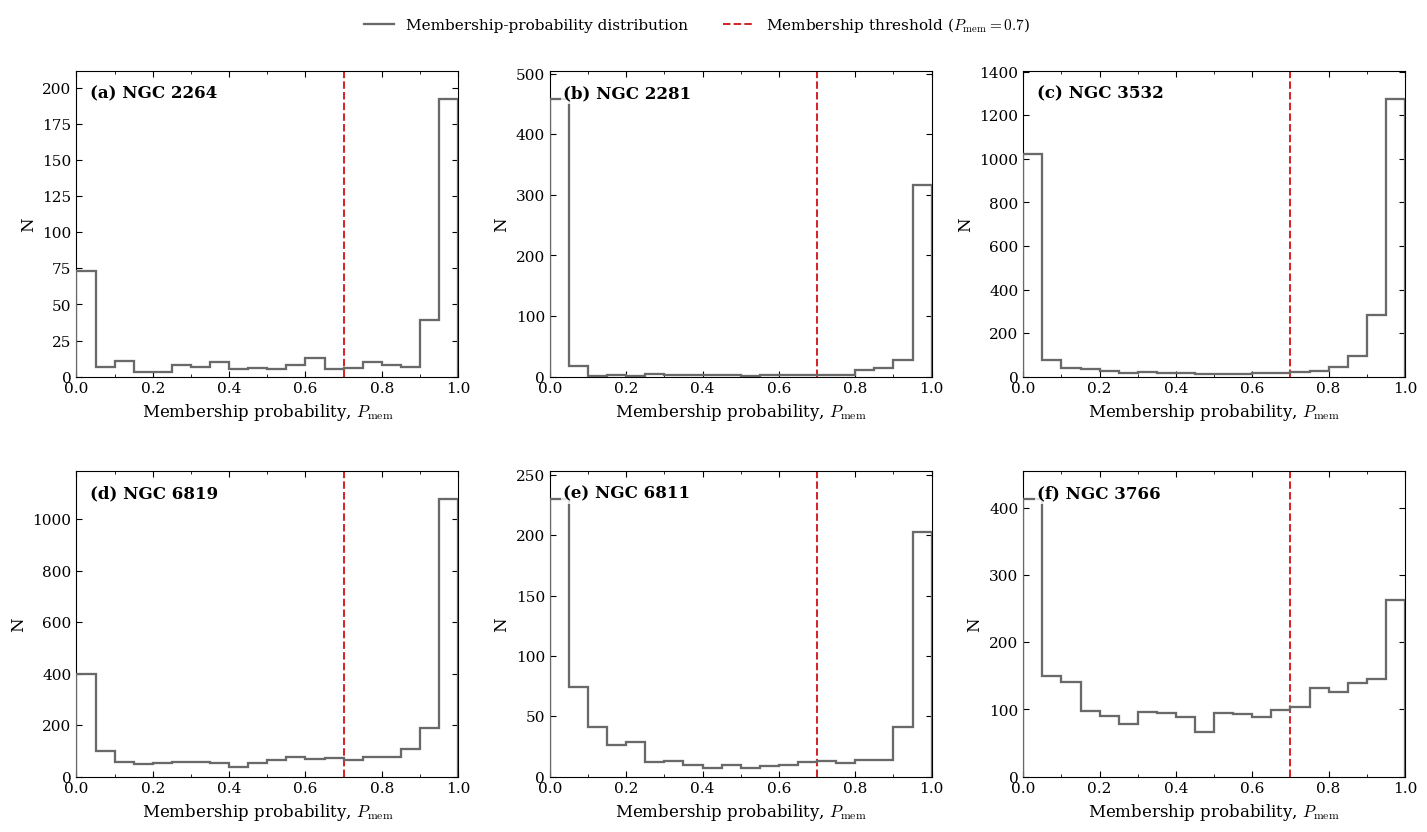}

\caption{Membership-probability distributions for the six
Silver Group clusters analyzed using the pyUPMASK
membership procedure:
(a) NGC~2264, (b) NGC~2281, (c) NGC~3532,
(d) NGC~6819, (e) NGC~6811, and (f) NGC~3766.
The gray step histograms show the distributions
of the final membership probabilities,
$P_{\rm mem}$, for stars with valid probabilities
between 0 and 1, using a bin width of 0.05.
The vertical red dashed lines mark the adopted
membership-probability threshold of
$P_{\rm mem}=0.7$.
Stars satisfying $P_{\rm mem}\geq0.7$
are selected as high-confidence cluster members
for the subsequent analysis.}
\label{fig:silver_group_histograms}
\end{figure*}

\item Isochrone Fitting: Once the members were identified, 
extinction- and distance-corrected CMDs were constructed in the 
$(G_{\rm BP}-G_{\rm RP})_0$ versus $M_G$ plane using \textit{Gaia}~DR3 
photometry (adopting the $A_V$ values in Table~\ref{tab:cluster_properties} 
and the \citealt{2019ApJ...877..116W} extinction law). Theoretical PARSEC 
isochrones \citep{2022AAA...665A.126N} were fitted to the observational 
data using the literature metallicity adopted for each cluster. The 
best-fitting single-star isochrones were then used to map the observed 
stars onto their corresponding evolutionary stage and to estimate the 
stellar parameters required for the subsequent $V_{\rm eq}$ calculation. 
To assess whether part of the observed MS broadening could plausibly 
arise from unresolved multiplicity, we additionally constructed the 
expected equal-mass binary sequence (q=1) for each cluster. For an unresolved 
binary composed of two identical stars, the combined flux is twice that 
of a single component, corresponding to a displacement of 
$\Delta M_G = -2.5\log_{10}(2) = -0.753$~mag at approximately unchanged 
color. The resulting $q=1$ binary sequence is therefore obtained by 
shifting the best-fitting single-star isochrone upward (brighter) by 
0.753~mag in the CMD, following the standard photometric treatment of 
equal-mass binaries \citep{1998MNRAS.300..977H,2025PASP..137f4202A}. 
Figure~\ref{fig:silver_group_cmds} shows both the single-star and 
equal-mass binary sequences superimposed on the cluster CMDs, with 
high-confidence members ($P_{\rm mem} \ge 0.7$) having measured $P_{\rm rot}$ 
color-coded by period. The binary sequence is used only as a reference 
for evaluating the possible contribution of unresolved binarity to the 
observed CMD morphology and is not treated as a definitive 
binary-identification criterion.

\begin{figure*}[htbp]
\centering
\includegraphics[width=\textwidth]{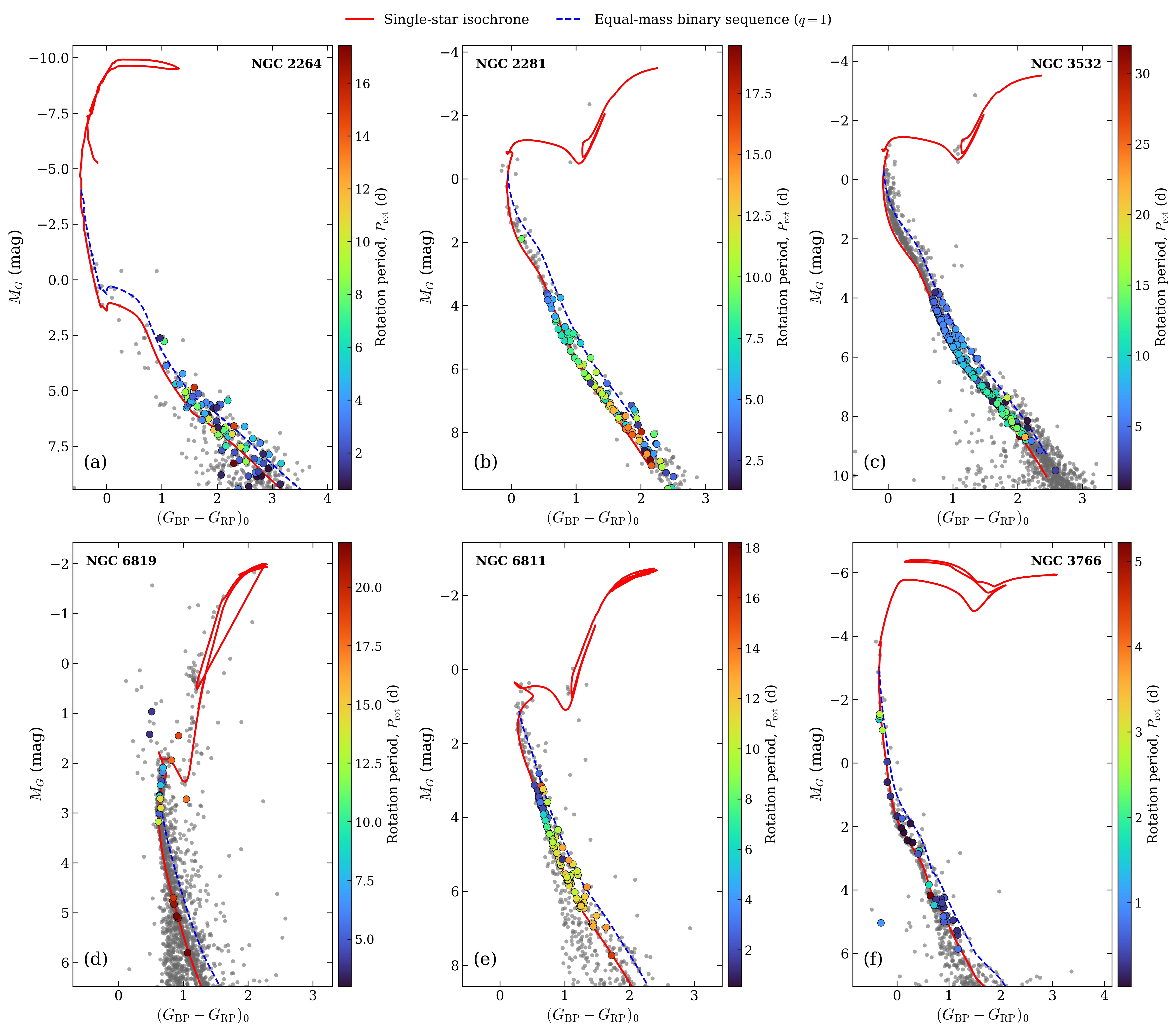}
\caption{Extinction-corrected color--magnitude diagrams (CMDs) for the
six Silver Group-only clusters subjected to membership analysis:
(a) NGC~2264, (b) NGC~2281, (c) NGC~3532,
(d) NGC~6819, (e) NGC~6811, and (f) NGC~3766.
The diagrams are presented in the intrinsic \textit{Gaia} color
$(G_{\rm BP}-G_{\rm RP})_0$ versus absolute \textit{Gaia} magnitude
$M_G$ plane, with the observed photometry corrected for
interstellar extinction and distance modulus.
The solid red curves represent the best-fitting single-star
PARSEC isochrones. The blue dashed curves indicate the
expected equal-mass unresolved-binary sequences ($q=1$),
obtained by shifting the corresponding single-star isochrones
by $\Delta M_G=-0.753$~mag at unchanged intrinsic color.
These binary sequences are restricted to the main-sequence
portions of the PARSEC isochrones and are truncated before
the post-main-sequence evolutionary phases.
They provide a photometric reference for assessing the possible
contribution of unresolved multiplicity to CMD broadening,
rather than a definitive binary-classification criterion.
Gray points represent all stars included in the membership analysis,
whereas colored points indicate high-confidence members
($P_{\rm mem}\geq0.7$) with available rotation-period
measurements. The color bars indicate $P_{\rm rot}$
in days, progressing from blue for shorter rotation periods
to red for longer periods.}
\label{fig:silver_group_cmds}
\end{figure*}

\item Rotation--Age--Metallicity Correlation: 
The derived rotational periods were compared with the 
cluster ages and metallicities to explore the evolution 
of stellar rotation across different physical regimes. 
Figure~\ref{fig:prot_bprp_gumus} presents the 
distribution of $P_{\rm rot}$ as a function of 
reddening-corrected $(G_{\rm BP}-G_{\rm RP})_0$ color 
indices for the Silver Group stars. To ensure high astrometric reliability and mitigate the effects of unresolved binarity, stars with \textit{Gaia} $\mathrm{RUWE} > 1.4$ were excluded in Figure~\ref{fig:prot_bprp_gumus}. The adopted threshold of $\mathrm{RUWE} = 1.4$ follows the commonly used \textit{Gaia} astrometric-quality criterion for identifying sources with potentially single-source astrometric solutions or possible multiplicity \citep{2022MNRAS.509.6205B,2023A&A...674A..34G}. \textit{Gaia}~DR3 non-single-star processing likewise adopted $\mathrm{RUWE} > 1.4$ as an initial criterion for identifying potential astrometric-binary candidates. We adopt this threshold rather than a more restrictive cut such as $\mathrm{RUWE} = 1.2$ in order to remove clearly sources without unnecessarily reducing the cluster rotation samples. Furthermore, the very young clusters NGC~2264 and NGC~3766 ($\lesssim 20$~Myr) were excluded from Figure~\ref{fig:prot_bprp_gumus} because a substantial fraction of their low-mass populations is still in the pre-main-sequence (PMS) phase. As illustrated by their CMDs in Figure~\ref{fig:silver_group_cmds}, these stars do not yet define the same converged main-sequence locus sampled by the older clusters. Their colors and luminosities are affected by ongoing contraction, while their rotation periods may additionally retain signatures of early disk coupling and/or disk dispersal. The displacement of young stars relative to the single-star isochrone therefore cannot be interpreted in the same way as the sequence width of an established main-sequence population, nor can it be attributed uniquely to unresolved binarity from the $q=1$. We consequently restrict the cross-cluster period--color comparison in Figure~\ref{fig:prot_bprp_gumus} to the more evolved clusters ($\sim 115$~Myr--2.5~Gyr), for which the rotational sequences provide a more homogeneous comparison of main-sequence magnetic braking. The upper and lower envelopes of the 
distributions, as well as the overall spread in $P_{\rm rot}$, 
are clearly visible across the full color range. 
However, a persistent fast-rotating tail remains 
evident, particularly in the Praesepe data, suggesting 
that a fraction of stars retain high angular momentum 
even at these advanced ages. Ultimately, stellar age 
remains the primary factor governing the overall 
rotational evolution observed across the sampled 
clusters. The distinct behavior of NGC~6811 in Figure~\ref{fig:prot_bprp_gumus}, which is related to its restricted color coverage and to spin-down stalling, is discussed in Section~\ref{sec:3}.

This short-period population, concentrated toward 
the red end of the Praesepe sequence, is consistent with 
the broad distribution of rotation periods previously 
reported for low-mass M dwarfs in this cluster 
\citep{2017ApJ...842...83D,Rampalli_2021}. The persistence 
of these sources after applying the \textit{Gaia} 
$\mathrm{RUWE}$ quality criterion suggests that the 
feature is not simply removed by excluding stars with 
potentially unvalid astrometric solutions. 
Nevertheless, unresolved multiplicity, 
period-identification uncertainties, and the distinct 
angular-momentum evolution of low-mass stars should be 
considered before attributing the entire population to a 
single physical mechanism.

    \item Cross-Validation of Methods:  
    Finally, the rotation velocity distributions 
    obtained for the Silver Group stars were 
    compared with the direct $v \sin i$ 
    measurements from the Gold Group.  
    This comparison was performed to assess the 
    consistency between the two methods and to 
    identify potential sources of observational or 
    systematic discrepancies.
\end{enumerate}

\begin{figure}[htbp]
  \centering
 \includegraphics[width=0.9\textwidth]{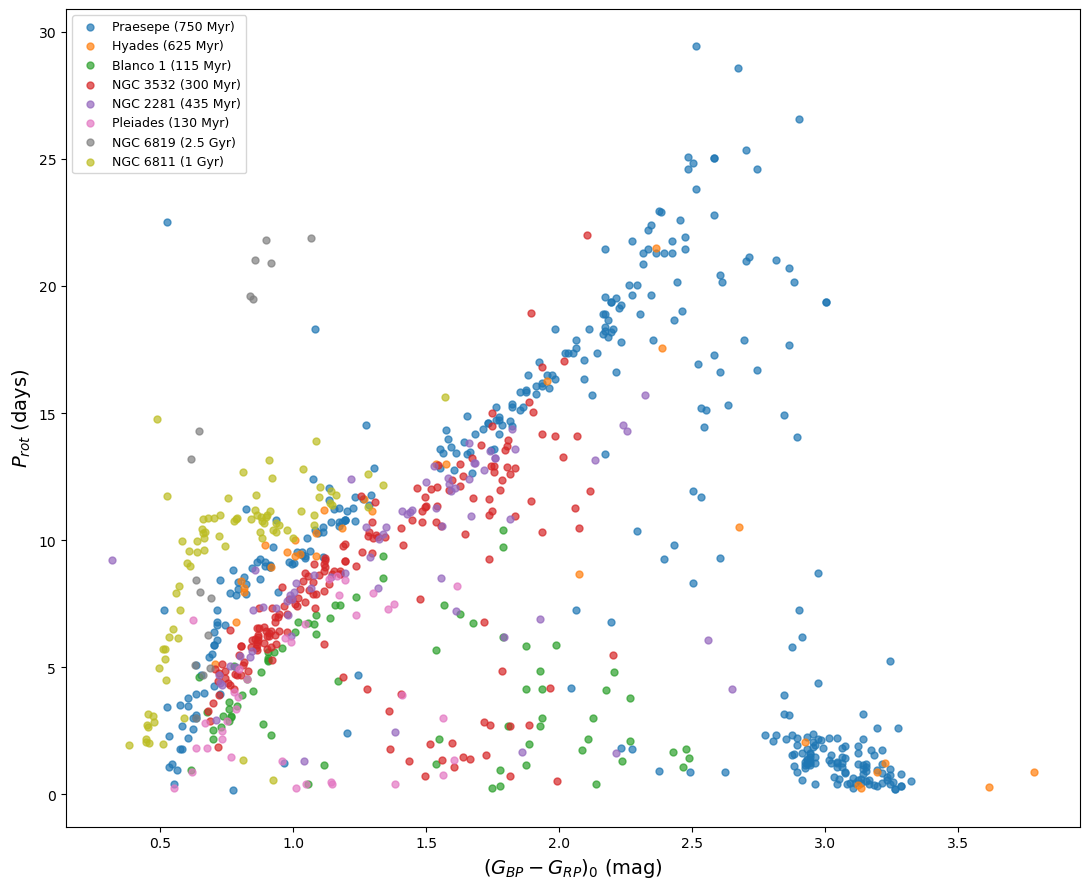}
 \caption{
  $P_{\rm rot}$ versus color index $(G_{\rm BP}-G_{\rm RP})_0$ diagram for the Silver Group stars. 
  Each point represents an individual star. 
  The colors correspond to different OCs of various ages. NGC~6811 covers only a restricted color range and partly overlaps with the Praesepe sequence at red colors (see in Section~3).}

\label{fig:prot_bprp_gumus}
\end{figure}

For widely extended clusters such as the Hyades, 
Pleiades, Blanco~1, and Praesepe, we adopted established 
high-precision membership catalogs to fully leverage 
\textit{Gaia}~DR3 astrometry, rather than performing an 
independent local analysis. This approach ensures that 
our sample for these well-studied systems is consistent 
with the most rigorous membership criteria available in 
the literature. Specifically, membership lists for the 
Pleiades, Praesepe, and Blanco~1 were adopted from 
\citet{2023AAA...677A.163A}, derived from \textit{Gaia}~DR3 
astrometric data, whereas for the Hyades cluster, the 
comprehensive catalog by \citet{2023yCat..22680030L}, 
combining \textit{Gaia}~DR3 and \textit{K2} photometry, 
was utilized.
These catalogs provide \textit{Gaia} source identifiers 
(\texttt{source\_id}), proper motions, parallaxes, and 
photometric parameters quantifying stellar membership 
probabilities. Confirmed members were cross-matched with 
the $P_{\rm rot}$ measurements used in this study to construct a 
homogeneous sample. This cross-identification also enabled a direct star-by-star 
comparison between the spectroscopic projected rotational 
velocities ($v \sin i$) and the photometrically derived 
equatorial velocities ($V_{\rm eq}$) for stars with both 
rotational diagnostics available. The final overlapping sample 
comprises 52 stars in Blanco~1, the Pleiades, and Praesepe, 
providing a common observational basis for testing the 
consistency of the two independent rotational diagnostics.
For these 52 stars, the apparent inclination factor was 
evaluated from $\sin i=(v\sin i)/V_{\rm eq}$, and the 
corresponding inclination angle was calculated whenever 
$\sin i \leq 1$. The central values satisfying 
$v\sin i>V_{\rm eq}$ were retained rather than discarded, 
because such boundary exceedances may arise from observation 
uncertainties and systematic effects affecting either 
diagnostic. The complete star-by-star comparison, including 
the reported uncertainties and derived inclination angles, is 
listed in Table~\ref{tab:unified_compare_vertical}. A detailed 
statistical assessment of these apparent boundary exceedances, 
including their significance relative to the combined 
measurement uncertainties and a Monte Carlo 
analysis, is presented in Section~\ref{sec:3}.

\startlongtable
\begin{deluxetable}{cccccccccc}
\setlength{\tabcolsep}{2pt}
\tablecaption{Unified comparison of the open cluster members across Blanco~1,
the Pleiades, and Praesepe that have complete data sets. For each star,
we list its \textit{Gaia}~DR3 ID, equatorial coordinates
($\alpha,\delta$), \textit{Gaia} photometry
($G$, $G_{\rm BP}-G_{\rm RP}$), rotation period
($P_{\rm rot}$), literature projected rotational velocity
($v \sin i$),
photometrically derived equatorial velocity
($V_{\rm eq}$), obtained from the measured rotation period and the
estimated stellar radius,
derived in this study, the percentage difference between
the photometrically derived and spectroscopic
rotational velocities,
and the calculated inclination angle ($i$).
If the central measured values satisfy
$v \sin i > V_{\rm eq}$,
the inclination angle is mathematically undefined
($\sin i > 1$) and is denoted by a dash (--).}
\label{tab:unified_compare_vertical}
\tablewidth{0pt}
\tablehead{
\colhead{\textit{Gaia~DR3} ID} & \colhead{RA} & \colhead{Dec} &
\colhead{$G$} & \colhead{$G_{\rm BP}-G_{\rm RP}$} &
\colhead{$P_{\rm rot}$} & \colhead{$v \sin i$} &
\colhead{$V_{\rm eq}$} & \colhead{Diff.} & \colhead{$i$} \\
\colhead{} & \colhead{($^\circ$)} & \colhead{($^\circ$)} &
\colhead{(mag)} & \colhead{(mag)} & \colhead{(d)} &
\colhead{(km~s$^{-1}$)} & \colhead{(km~s$^{-1}$)} &
\colhead{(\%)} & \colhead{($^\circ$)}
}
\startdata
\multicolumn{10}{l}{Blanco 1} \\
2332907487931865600 & 0.3083 & $-29.4217$ & 12.220 & 0.930 & 5.610 & $8.60 \pm 0.43$ & $7.53 \pm 0.38$ & $--$ & -- \\
2320638179411803648 & 1.9571 & $-30.4898$ & 12.210 & 0.930 & 5.280 & $8.00 \pm 0.40$ & $8.01 \pm 0.40$ & $+0.13$ & 87.14 \\
\hline
\multicolumn{10}{l}{Pleiades} \\
64934893291213952 & 57.1170 & $+23.3010$ & 12.200 & 1.320 & $0.235$ & $140.00 \pm 7.00$ & $143.16 \pm 7.72$ & $+2.26$ & 77.94 \\
64930495244783616 & 57.3860 & $+23.3800$ & 9.030 & 0.587 & $0.239$ & $130.00 \pm 6.50$ & $285.36 \pm 15.40$ & $+119.51$ & 27.10 \\
64959662365552384 & 56.7810 & $+23.2260$ & 13.100 & 1.600 & $0.389$ & $84.00 \pm 4.20$ & $80.25 \pm 4.33$ & $--$ & -- \\
68310359628169472 & 56.0910 & $+24.7680$ & 12.600 & 1.390 & $0.411$ & $73.00 \pm 3.65$ & $79.83 \pm 4.30$ & $+9.36$ & 66.13 \\
65281166437426176 & 56.3870 & $+24.3030$ & 13.000 & 1.590 & $0.398$ & $64.00 \pm 3.20$ & $79.20 \pm 4.27$ & $+23.75$ & 53.91 \\
65208396808627840 & 56.9230 & $+23.9720$ & 13.000 & 1.550 & $0.483$ & $50.00 \pm 2.50$ & $65.26 \pm 3.52$ & $+30.52$ & 50.01 \\
65013474012743936 & 56.9220 & $+23.7400$ & 13.300 & 1.650 & $0.781$ & $50.00 \pm 2.50$ & $39.19 \pm 2.11$ & $--$ & -- \\
64808204638390912 & 56.6600 & $+22.9200$ & 9.310 & 0.657 & $6.840$ & $40.00 \pm 2.00$ & $9.31 \pm 0.50$ & $--$ & -- \\
68296890611072384 & 56.0150 & $+24.5040$ & 10.500 & 0.904 & $1.480$ & $38.20 \pm 1.91$ & $31.29 \pm 1.69$ & $--$ & -- \\
66781832308018176 & 56.6180 & $+24.4340$ & 10.900 & 0.961 & $1.310$ & $37.20 \pm 1.86$ & $32.13 \pm 1.73$ & $--$ & -- \\
69819027020489088 & 56.3510 & $+24.8860$ & 9.570 & 0.685 & $1.810$ & $33.20 \pm 1.66$ & $32.15 \pm 1.73$ & $--$ & -- \\
64952829074688896 & 56.6670 & $+23.1100$ & 9.300 & 0.642 & $1.820$ & $31.40 \pm 1.57$ & $35.00 \pm 1.89$ & $+11.46$ & 63.79 \\
65225611037551360 & 56.6640 & $+24.1030$ & 9.200 & 0.623 & $0.870$ & $28.60 \pm 1.43$ & $74.61 \pm 4.03$ & $+160.87$ & 22.54 \\
66462939577861248 & 57.6670 & $+23.9330$ & 10.200 & 0.780 & $2.160$ & $22.00 \pm 1.10$ & $23.00 \pm 1.24$ & $+4.55$ & 73.04 \\
65020414679879296 & 56.9690 & $+23.9410$ & 9.760 & 0.708 & $2.800$ & $20.10 \pm 1.01$ & $19.91 \pm 1.07$ & $--$ & -- \\
68294554148575232 & 55.9040 & $+24.3940$ & 13.600 & 1.830 & $1.370$ & $16.00 \pm 0.80$ & $21.37 \pm 1.15$ & $+33.56$ & 48.48 \\
66523893753437824 & 57.1090 & $+24.0480$ & 9.900 & 0.734 & $2.490$ & $15.40 \pm 0.77$ & $21.89 \pm 1.18$ & $+42.14$ & 44.71 \\
64941211186036352 & 57.1440 & $+23.4350$ & 10.200 & 0.790 & $2.890$ & $14.20 \pm 0.71$ & $17.19 \pm 0.93$ & $+21.06$ & 55.70 \\
66517468482370304 & 57.0710 & $+23.8900$ & 10.200 & 0.798 & $3.820$ & $11.20 \pm 0.56$ & $13.01 \pm 0.70$ & $+16.16$ & 59.42 \\
65750627840192256 & 58.8710 & $+23.7720$ & 13.500 & 1.740 & $3.020$ & $10.00 \pm 0.50$ & $9.95 \pm 0.54$ & $--$ & -- \\
66832100605159424 & 57.0740 & $+25.0480$ & 10.700 & 0.918 & $4.530$ & $9.80 \pm 0.49$ & $9.76 \pm 0.53$ & $--$ & -- \\
64936508198907904 & 57.1890 & $+23.3390$ & 12.900 & 1.510 & $3.920$ & $9.80 \pm 0.49$ & $8.11 \pm 0.44$ & $--$ & -- \\
65680499614460800 & 57.9890 & $+23.3390$ & 12.700 & 1.470 & $7.300$ & $6.20 \pm 0.31$ & $4.43 \pm 0.24$ & $--$ & -- \\
68317609532996480 & 55.7620 & $+24.6700$ & 11.700 & 1.120 & $6.690$ & $5.90 \pm 0.30$ & $5.55 \pm 0.30$ & $--$ & -- \\
66787119410915072 & 56.6620 & $+24.5200$ & 12.900 & 1.510 & $7.480$ & $5.90 \pm 0.30$ & $4.25 \pm 0.23$ & $--$ & -- \\
66799763794633856 & 56.5270 & $+24.5670$ & 12.400 & 1.340 & $7.050$ & $5.60 \pm 0.28$ & $4.74 \pm 0.26$ & $--$ & -- \\
66800592725851776 & 56.5490 & $+24.6220$ & 11.400 & 1.050 & $5.980$ & $5.60 \pm 0.28$ & $6.46 \pm 0.35$ & $+15.36$ & 60.10 \\
64923279699744256 & 57.2600 & $+23.2520$ & 11.500 & 1.050 & $6.150$ & $5.30 \pm 0.27$ & $6.15 \pm 0.33$ & $+16.04$ & 59.52 \\
65010549138050944 & 56.8060 & $+23.7140$ & 12.200 & 1.260 & $7.850$ & $5.30 \pm 0.27$ & $4.29 \pm 0.23$ & $--$ & -- \\
68322145018429952 & 56.0580 & $+24.7790$ & 10.600 & 0.887 & $4.030$ & $5.10 \pm 0.26$ & $11.23 \pm 0.60$ & $+120.20$ & 27.01 \\
66809491897360896 & 56.7290 & $+24.8340$ & 10.400 & 0.834 & $3.370$ & $5.10 \pm 0.26$ & $14.07 \pm 0.76$ & $+175.88$ & 21.25 \\
64989490915460608 & 57.0460 & $+23.5070$ & 13.700 & 1.820 & $8.190$ & $5.00 \pm 0.25$ & $3.55 \pm 0.19$ & $--$ & -- \\
65010239900405504 & 56.7780 & $+23.7150$ & 12.000 & 1.220 & $8.480$ & $4.80 \pm 0.24$ & $4.17 \pm 0.00$ & $--$ & -- \\
65677372878285312 & 57.7140 & $+23.3290$ & 12.200 & 1.260 & $8.450$ & $4.00 \pm 0.20$ & $3.98 \pm 0.21$ & $--$ & -- \\
66799768088857856 & 56.5290 & $+24.5630$ & 12.700 & 1.450 & $7.910$ & $3.80 \pm 0.19$ & $4.11 \pm 0.22$ & $+8.16$ & 67.60 \\
66501181966524800 & 57.3880 & $+23.7950$ & 10.700 & 0.887 & $4.940$ & $3.60 \pm 0.18$ & $8.95 \pm 0.48$ & $+148.61$ & 23.72 \\
66816295125702144 & 56.8900 & $+24.6840$ & 12.500 & 1.400 & $8.600$ & $3.30 \pm 0.17$ & $3.84 \pm 0.21$ & $+16.36$ & 59.25 \\
\hline
\multicolumn{10}{l}{Praesepe} \\
659741233329151744 & 129.0100 & $+19.0730$ & 18.304 & 3.230 & $0.327$ & $24.80 \pm 1.24$ & $39.70 \pm 2.68$ & $+60.08$ & 38.66 \\
662768914687563776 & 129.0370 & $+19.2300$ & 15.466 & 2.340 & $18.210$ & $1.00 \pm 0.05$ & $1.40 \pm 0.08$ & $+40.00$ & 45.58 \\
664352245791631488 & 129.0480 & $+19.8780$ & 14.780 & 2.020 & $18.554$ & $1.10 \pm 0.06$ & $1.60 \pm 0.09$ & $+45.45$ & 43.43 \\
664366024046570112 & 129.0650 & $+20.1200$ & 14.908 & 2.070 & $16.515$ & $1.20 \pm 0.06$ & $1.60 \pm 0.09$ & $+33.33$ & 48.59 \\
664353860699329920 & 129.0790 & $+19.8990$ & 16.262 & 2.640 & $9.540$ & $1.60 \pm 0.08$ & $2.40 \pm 0.13$ & $+50.00$ & 41.81 \\
664379974100333568 & 129.0910 & $+20.2050$ & 15.710 & 2.470 & $10.152$ & $1.70 \pm 0.09$ & $2.50 \pm 0.14$ & $+47.06$ & 42.84 \\
664365852247876864 & 129.0930 & $+20.1190$ & 17.369 & 2.910 & $2.318$ & $4.70 \pm 0.24$ & $7.10 \pm 0.05$ & $+51.06$ & 41.45 \\
664353757620108544 & 129.1390 & $+19.9150$ & 15.428 & 2.310 & $9.853$ & $1.90 \pm 0.10$ & $1.30 \pm 0.07$ & $--$ & -- \\
659765220718853504 & 129.1520 & $+19.1850$ & 14.067 & 1.790 & $13.352$ & $3.50 \pm 0.18$ & $2.30 \pm 0.13$ & $--$ & -- \\
664367020479085568 & 129.1880 & $+20.1460$ & 17.728 & 3.080 & $2.226$ & $4.40 \pm 0.22$ & $6.60 \pm 0.39$ & $+50.00$ & 41.81 \\
664286721770683136 & 129.2250 & $+19.6170$ & 17.808 & 3.110 & $1.900$ & $5.10 \pm 0.26$ & $7.80 \pm 0.46$ & $+52.94$ & 40.83 \\
664286446892777472 & 129.2320 & $+19.5990$ & 16.026 & 2.570 & $11.832$ & $1.40 \pm 0.07$ & $1.90 \pm 0.10$ & $+35.71$ & 47.46 \\
664407427531262464 & 129.2490 & $+20.4070$ & 14.238 & 1.860 & $15.257$ & $1.50 \pm 0.08$ & $2.10 \pm 0.11$ & $+40.00$ & 45.58 \\
\enddata
\end{deluxetable}

The derivation of $V_{\rm eq}$ for stars in the Silver 
Group requires a precise determination of stellar radii ($R$), 
which are then combined with $P_{\rm rot}$. Since direct 
interferometric radius measurements are not available for 
our sample, we employed a two-stage computational pipeline 
based on isochrone matching and fundamental stellar 
atmosphere relations.

For each cluster, the observational photometric 
data---the extinction- and distance-corrected absolute 
magnitude $M_G$ and the reddening-corrected color index 
$(G_{\rm BP} - G_{\rm RP})_0$---were mapped onto the CMD. 
To ensure a consistent comparison between observations and 
models, theoretical PARSEC isochrones 
\citep{2022AAA...665A.126N} were used. The best-fit 
isochrone point for each observed star was then identified 
by minimizing the Euclidean distance in the CMD. From the 
best-fit isochrone point, the effective temperature ($T_{\rm eff}$) 
and luminosity ($L$) were extracted. The stellar radius 
was subsequently derived from the Stefan--Boltzmann law in 
solar units. Finally, the equatorial rotational velocity was computed 
via $V_{\rm eq} = 2\pi R / P_{\rm rot}$. The uncertainty 
on the derived $V_{\rm eq}$ values was estimated through 
error propagation along the derivation chain. 

\section{Results and Discussion} \label{sec:3}

We present a unified analysis of stellar rotation across 
20 OCs by combining $v \sin i$ measurements from the Gold 
Group with photometrically derived $V_{\rm eq}$ values from 
the Silver Group. By bridging period- and velocity-based 
observational diagnostics within a single, self-consistent 
framework, this dual approach allows us to examine 
rotational evolution while accounting for geometric 
projection effects and observational selection biases. 
In the following subsections, we examine rotational evolution across age and CMD morphology, evaluate the cross-consistency between spectroscopic and photometric velocity diagnostics, and test the influence of stellar metallicity.

\subsection{CMD Morphology and Multiplicity Constraints}

The CMD morphology in Figure~\ref{fig:silver_group_cmds} 
provides an additional diagnostic for evaluating possible sources of 
MS sequence broadening. The equal-mass ($q=1$) binary sequence marks the 
maximum photometric brightening expected for two identical unresolved 
main-sequence components, whereas binaries with lower mass ratios are 
expected to populate the region between the single-star and equal-mass 
binary sequences \citep{1998MNRAS.300..977H,2025PASP..137f4202A}. 
As a result, departures from the single-star isochrone cannot be 
attributed uniquely to stellar rotation, since unresolved multiplicity, 
evolutionary state, differential extinction, and rotation-dependent 
structural or gravity-darkening effects may all contribute to the 
observed CMD broadening. NGC~3532 provides a useful example of this 
degeneracy. Its CMD shows a visually noticeable population of 
short-period rotators displaced toward the red side of the single-star 
sequence. We therefore tested whether the isochrone-relative color 
displacement, $\Delta(G_{\rm BP}-G_{\rm RP})_0$, is systematically 
related to $P_{\rm rot}$ over $12.0 < G < 18.2$~mag. No statistically 
significant global correlation was detected (Spearman $\rho = 0.084$, 
$p = 0.202$), and the color-residual distributions of the fastest and 
slowest rotation-period quartiles were likewise statistically 
indistinguishable (Mann--Whitney $p_{\rm MW} = 0.464$). Thus, although 
the CMD morphology visually suggests a possible rotational contribution, 
the present data do not support attributing the redward displacement in 
NGC~3532 uniquely to rotation. The combined single-star and binary-sequence 
comparison instead motivates a conservative interpretation in which 
rotation and unresolved multiplicity may both contribute to the observed 
spread.

Recent radial-velocity evidence provides an additional constraint on 
the role of binary interactions in shaping the rotational properties 
of eMSTO populations. \citet{2026arXiv261108925Z} examined 
slow-rotator candidates using ground-based spectroscopy for eight 
open clusters and \textit{Gaia}~DR3 radial velocities for a larger 
sample of 40 clusters. They found that the observed radial-velocity 
dispersions are systematically lower than those predicted for 
populations dominated by close, tidally synchronized binaries. Their 
results therefore suggest that tidal braking is unlikely to be the 
dominant origin of the slow-rotator population, although contributions 
from undetected or wider binaries cannot be excluded. Importantly, this 
conclusion concerns the dynamical influence of close binaries and does 
not eliminate the photometric displacement caused by unresolved 
multiplicity. Accordingly, the equal-mass binary sequences ($q=1$) shown in 
Figure~\ref{fig:silver_group_cmds} remain useful photometric reference 
loci, while the observed CMD broadening is interpreted as potentially 
arising from multiple physical mechanisms.

\subsection{Global Velocity Trends and Age-Dependent Spin-Down}
\begin{figure*}[ht!]
\centering
\includegraphics[width=\textwidth]{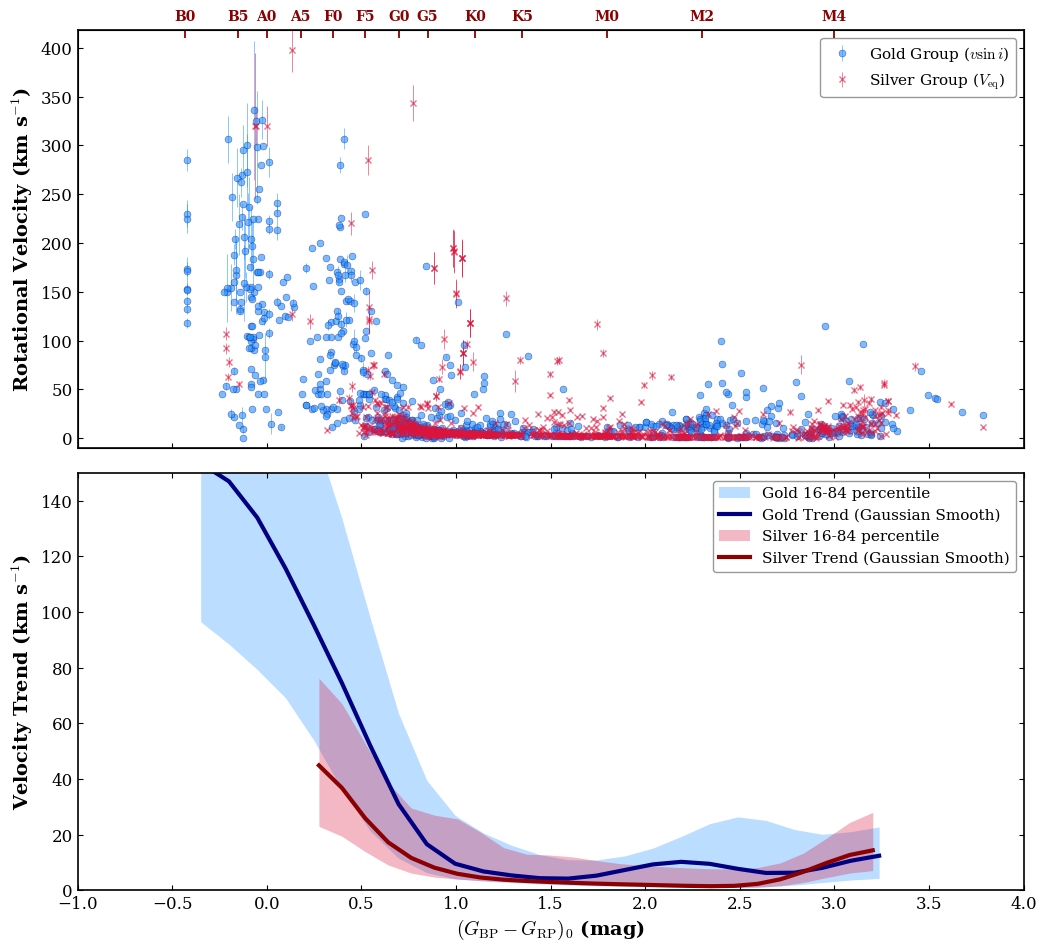}
\caption{Global comparison of rotational velocities for the Gold ($v \sin i$) and Silver ($V_{\rm eq}$) groups across all analyzed OCs. The upper panel presents the individual stellar measurements along with their velocity error bars. The lower panel highlights the underlying color-dependent rotational trends using a Gaussian-smoothed running median alongside the 16th--84th percentile ($1\sigma$) shaded spread. The shared morphological profile illustrates the sharp drop in rotational velocity across early spectral types (the Kraft break) followed by a gradual decline via magnetized-wind braking toward cooler stars. Approximate main-sequence spectral types mapped from the \citet{2013ApJS..208....9P} dwarf calibration are indicated along the top axis as an observational reference scale.}
\label{fig:global_comparison}
\end{figure*}

The relationship between stellar age and rotation is prominently reflected across our sample, although the youngest systems require a distinct evolutionary interpretation. Young clusters such as NGC~2264 and NGC~3766 ($\lesssim 20$~Myr) are dominated by rapid rotators ($P_{\rm rot} \lesssim 5$~days) and harbor substantial pre-main-sequence (PMS) populations, as seen in their CMDs in Figure~\ref{fig:silver_group_cmds}. Because their rotation still reflects ongoing contraction and early disk-coupling histories, these two clusters are excluded from the mature main-sequence period--color comparison in Figure~\ref{fig:prot_bprp_gumus}. Beginning with intermediate-age clusters such as Blanco~1 and the Pleiades ($\sim 115$--130~Myr), the rotational distribution broadens and extends up to $P_{\rm rot} \approx 10$~days, marking the onset of main-sequence rotational spin-down. In older clusters, including the Hyades and Praesepe ($\sim 625$--750~Myr), stars converge onto a tightly constrained slow-rotator sequence that reaches $P_{\rm rot} \gtrsim 15$~days toward cooler spectral types. NGC~6819 ($\sim 2.5$~Gyr) extends this spin-down progression to older ages, whereas the $\sim 1$~Gyr cluster NGC~6811 exhibits a distinct morphology at shorter periods, which is discussed below in the context of spin-down stalling. Figure~\ref{fig:global_comparison} summarizes these global color-dependent velocity envelopes across the all Gold and Silver Group (see also Table~\ref{tab:velocity_statistics}). Because the relation between intrinsic color, effective temperature, and stellar mass varies across PMS contraction, main-sequence evolution, and MSTO, $(G_{\rm BP}-G_{\rm RP})_{0}$ and the spectral types are used here as an observational comparison coordinate rather than an age-invariant mass proxy.

\begin{table}[ht!]
\centering
\caption{Global sample statistics, median velocity uncertainties, and Pearson correlation results for the color-dependent rotational trends of the Gold and Silver groups. The correlation analysis was performed across two color domains: the full overlap region ($-0.21 \le (G_{\rm BP}-G_{\rm RP})_0 \le 3.79$), which includes both early- and late-type stars and spans the transition associated with the Kraft break, and the late-type overlap region ($0.40 \le (G_{\rm BP}-G_{\rm RP})_0 \le 3.79$), which focuses on cooler stars governed by magnetized-wind braking. The statistically significant correlations indicate that the two observational diagnostics recover broadly similar color-dependent rotational trends within their overlapping domains. However, differences in cluster age distributions, inclination effects, and observational selection prevent these correlations from being interpreted as evidence of identical angular-momentum-loss mechanisms.}
\label{tab:velocity_statistics}
\begin{tabular}{lcc}
\hline\hline
Parameter & Gold Group & Silver Group \\
\hline
Sample Size ($N$) & 834 & 993 \\
Median Error ($\sigma_{v}$) & $\sim 0.19$ km~s$^{-1}$ & $\sim 0.42$ km~s$^{-1}$ \\
\hline
\multicolumn{3}{c}{Trend Correlation 1: Full Overlap Region ($-0.21 \le (G_{\rm BP}-G_{\rm RP})_0 \le 3.79$)} \\
\hline
Pearson's $r$ & \multicolumn{2}{c}{0.7795} \\
$p$-value & \multicolumn{2}{c}{$< 0.0001$} \\
\hline
\multicolumn{3}{c}{Trend Correlation 2: Late-Type Region ($0.40 \le (G_{\rm BP}-G_{\rm RP})_0 \le 3.79$)} \\
\hline
Pearson's $r$ & \multicolumn{2}{c}{0.5572} \\
$p$-value & \multicolumn{2}{c}{0.0163 } \\
\hline
\end{tabular}
\end{table}

NGC~6811 in Figure~\ref{fig:prot_bprp_gumus} appears distinct 
from those of the other intermediate-age and old clusters (e.g., NGC~2281, 
NGC~3532, Praesepe, and the Hyades). This difference may reflect both the 
restricted observational coverage of NGC~6811 and intrinsic differences in 
rotational evolution. First, NGC~6811 is a distant cluster 
\citep[$\sim 1.15$~kpc;][]{2019ApJ...879...49C} observed in the 
\textit{Kepler} field, and its period sample covers only a restricted color 
range ($0.4 \lesssim (G_{\rm BP}-G_{\rm RP})_0 \lesssim 1.7$; see Table~A1), 
whereas the nearby clusters extend to M dwarfs. The sequences are therefore 
not directly comparable over the full color range. Second, previously 
reported stalled spin-down behavior provides a plausible physical 
interpretation of this morphology. \citet{2011ApJ...733L...9M} found a tight 
color--period sequence in NGC~6811, and \citet{2019ApJ...879...49C}, after 
extending the sample to lower masses, showed that its sequence deviates from 
the projection of younger clusters and overlaps with that of Praesepe below 
$T_{\rm eff} \approx 4295$~K. They interpreted this as a temporary epoch of 
stalled spin-down, previously suggested for NGC~752 \citep{2018ApJ...862...33A} 
and later extended to Ruprecht~147 and NGC~6819 \citep{2020ApJ...904..140C}. 
\citet{Santos2025NGC6811} also 
report signatures of spin-down stalling in NGC~6811 and link them to 
core--envelope coupling. Taken together, these findings suggest that the 
distinctive rotational morphology of NGC~6811 is consistent with previously 
reported stalled spin-down behavior. Nevertheless, differences in sample 
coverage, observational selection, and possible period-identification 
uncertainties cannot be completely excluded. Therefore, while the 
metallicity difference between Praesepe ($[\mathrm{Fe/H}] = +0.14$~dex) and 
NGC~6811 ($[\mathrm{Fe/H}] = 0.00$~dex) provides a motivation for examining a 
possible chemical-composition dependence, their rotational overlap cannot be 
attributed uniquely to metallicity because spin-down stalling in NGC~6811 
provides an important competing explanation. We therefore examine the 
metallicity dependence explicitly below using the cluster rotational 
sequences and a fixed-color statistical test.
    
\subsection{Cross-Validation of Spectroscopic and Photometric Diagnostics}

Rigorous evaluation of stellar rotation requires accounting for 
geometric projection effects as well as observational uncertainties and 
selection biases. For a stellar population with randomly oriented spin 
axes in three-dimensional space, the expected mean projection factor is 
$\langle \sin i \rangle = \pi/4 \approx 0.785$ 
\citep{1950ApJ...111..142C,2010MNRAS.402.1380J}. Across standardized 
dereddened color bins in the intermediate-color regime 
($0.60 \leq (G_{\rm BP}-G_{\rm RP})_0 \leq 1.20$~mag, corresponding to 
G- to early-K dwarfs), the median velocity ratios 
$\langle v\sin i\rangle/\langle V_{\rm eq}\rangle$ for Blanco~1 (0.798) 
and Praesepe (0.791) agree closely with this isotropic expectation, 
supporting the statistical consistency of our photometric $V_{\rm eq}$ 
scale with independent spectroscopic measurements. By contrast, the 
Pleiades yields a larger full-sample ratio (1.904) because the Gold 
Group includes rapidly rotating B8--A8 stars \citep{2020ApJ...901...91T} 
that are poorly represented in the period-based Silver Group due to 
their thin convective envelopes. Bin-by-bin Mann--Whitney $U$-tests 
within cluster-specific color intervals 
(Appendix Table~\ref{tab:unified_vsini_veq_bins}) and two-sample 
Kolmogorov--Smirnov (KS) tests on the empirical cumulative distribution 
functions (CDFs; Appendix Figure~\ref{fig:praesepe_cluster_validation}) reinforce this phenomenon: within 
the common color-support domain, the Pleiades shows no significant 
bin-wise offsets or CDF difference ($D = 0.128$, $p = 0.613$), whereas 
Blanco~1 ($D = 0.248$, $p = 3.59 \times 10^{-3}$; two of three bins 
significant after Bonferroni correction) and Praesepe ($D = 0.134$, 
$p = 2.01 \times 10^{-2}$; four of five bins significant) exhibit 
localized distributional differences driven by geometric $\sin i$ 
projection, sample coverage, and color-dependent sensitivity rather than 
inconsistent overall velocity scales.

\begin{figure*}[ht!]
\centering
\includegraphics[width=\textwidth]{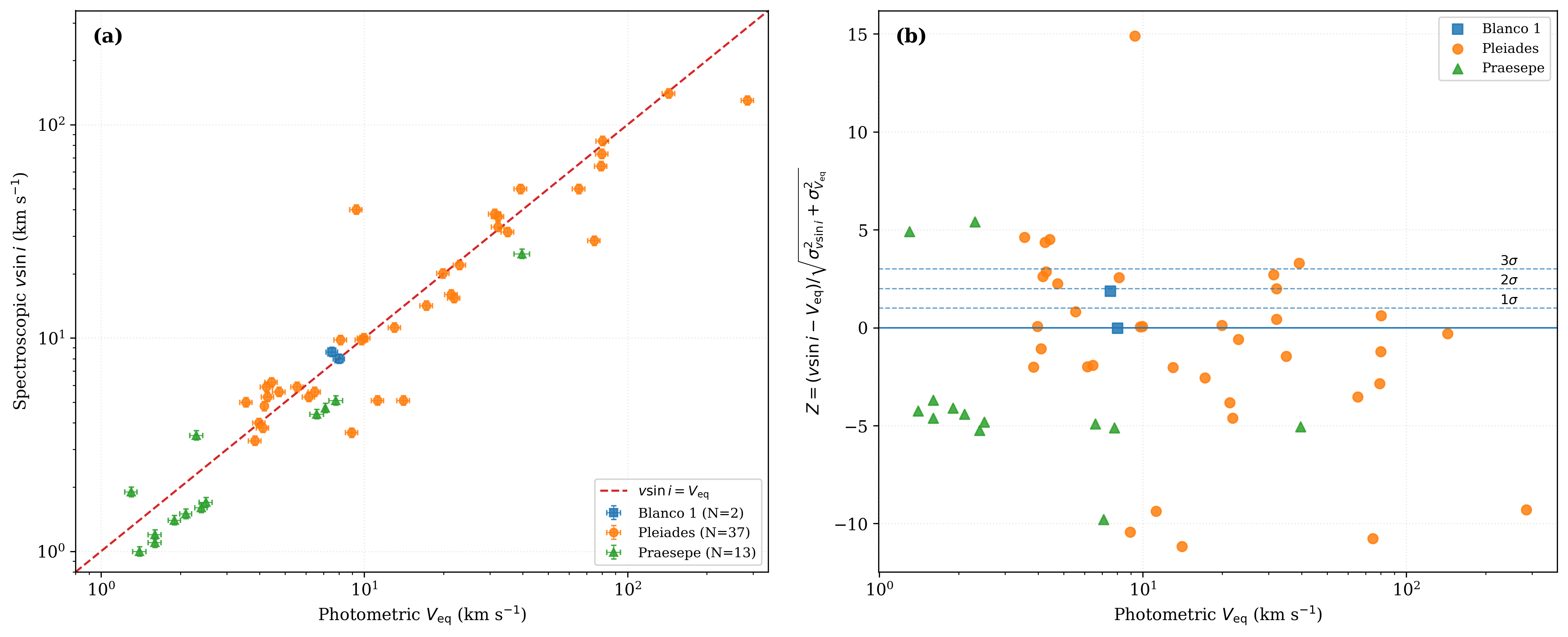}
\caption{Star-by-star cross-validation of photometrically derived equatorial velocities ($V_{\rm eq}$) against spectroscopic projected rotational velocities ($v\sin i$) for the 52 stars with both diagnostics in Blanco~1, the Pleiades, and Praesepe. (a) Observed $v\sin i$ versus $V_{\rm eq}$ with reported $1\sigma$ uncertainties; the dashed line marks the physical boundary $v\sin i = V_{\rm eq}$. (b) Uncertainty-normalized velocity residuals ($Z$) relative to the $v\sin i = V_{\rm eq}$ boundary, with horizontal lines indicating $Z = 0$ and the $1\sigma$, $2\sigma$, and $3\sigma$ levels.}
\label{fig:vsini_veq_validation}
\end{figure*}

To complement these population-level comparisons with a direct 
star-by-star test, Figure~\ref{fig:vsini_veq_validation} compares 
spectroscopic $v\sin i$ against photometrically derived $V_{\rm eq}$ for 
all 52 stars possessing both diagnostics in Blanco~1, the Pleiades, and 
Praesepe (Table~\ref{tab:unified_compare_vertical}). Although 21 of the 
52 stars (40.38\%) have central values exceeding the physical boundary 
$v\sin i = V_{\rm eq}$ (Figure~\ref{fig:vsini_veq_validation}a), 
evaluating their uncertainty-normalized residuals ($Z$; 
Figure~\ref{fig:vsini_veq_validation}b) reveals that only 14 (26.92\%), 
12 (23.08\%), and 7 (13.46\%) exceed the boundary at more than 
$1\sigma$, $2\sigma$, and $3\sigma$, respectively. Central values 
yielding apparent $\sin i > 1$ therefore substantially overstate the 
incidence of statistically significant discrepancies.

To test whether apparent boundary exceedances can arise from 
observational and systematic effects when underlying stellar 
inclinations are physically valid, we conducted a forward Monte Carlo 
 analysis bootstrapping the observed $V_{\rm eq}$ 
distribution of the 52-star overlap sample under isotropic spin-axis 
orientations (see in Table~\ref{tab:mc_sensitivity}).

Empirically, the incidence of central $v\sin i > V_{\rm eq}$ exceedances decreases with cluster age from 48.7\% (19/39) in the younger active clusters (the Pleiades and Blanco~1) to 15.4\% (2/13) in Praesepe. Physically, such apparent exceedances are expected to arise from unresolved spectroscopic binaries, their blended absorption lines inflate $v\sin i$, and from latitudinal differential rotation with high-latitude spots in young active stars, where non-equatorial modulation periods underestimate $V_{\rm eq}$ \citep{2003A&A...408..707R,2009MNRAS.400..451C}. In the cool-dwarf and slow-rotator regimes, spectroscopic resolution or broadening effect of $\sim 3$--$5$~km~s$^{-1}$ \citep{1981A&A....93..235B,2012AJ....143...93R} and magnetic radius inflation relative to non-magnetic isochrones in active cool stars \citep{2015MNRAS.449.4131S} further elevate $(v\sin i)/V_{\rm eq}$. Because these mechanisms cannot be uniquely separated on a star-by-star basis, boundary-exceedance stars are retained without assigning a single physical cause. Taken together, Figure~\ref{fig:vsini_veq_validation}, the star-by-star $Z$ analysis, the Monte Carlo analysis, and the close agreement with the isotropic $\pi/4$ expectation in Blanco~1 and Praesepe confirm that the photometric $V_{\rm eq}$ pipeline reliably recovers stellar rotational properties at the population level.

\begin{deluxetable}{lcc}
\tablecaption{Monte Carlo  analysis of the fraction of stars satisfying $v\sin i > V_{\rm eq}$. The simulations bootstrap the observed $V_{\rm eq}$ distribution of the 52 stars in Table~\ref{tab:unified_compare_vertical} and assume isotropically oriented spin axes. Individual rows isolate the influence of measurement uncertainties and illustrative systematic effects. The spectroscopic velocity-floor, unresolved-binary, and $V_{\rm eq}$-bias prescriptions are sensitivity-test assumptions rather than fitted physical parameters. The final row gives the observed fraction in Table~\ref{tab:unified_compare_vertical}. Monte Carlo uncertainties represent finite-simulation sampling errors only and do not include uncertainty in the adopted systematic prescriptions.\label{tab:mc_sensitivity}}
\tablewidth{0pt}
\tablehead{
\colhead{Scenario} & \colhead{$v\sin i > V_{\rm eq}$} & \colhead{MC error} \\
\colhead{} & \colhead{(\%)} & \colhead{(\%)}
}
\startdata
Ideal isotropic population & 0.00 & 0.00 \\
Measurement errors only & 15.14 & 0.11 \\
Spectroscopic velocity floor only & 48.39 & 0.16 \\
Unresolved-binary proxy only & 14.35 & 0.11 \\
$V_{\rm eq}$ systematic bias only & 29.27 & 0.14 \\
Measurement errors + velocity floor & 49.68 & 0.16 \\
Measurement errors + binary proxy & 25.32 & 0.14 \\
Measurement errors + $V_{\rm eq}$ bias & 27.37 & 0.14 \\
All assumed effects combined & 63.69 & 0.15 \\
\hline
Observed sample (Table~\ref{tab:unified_compare_vertical}) & 40.38 (21/52) & -- \\
\enddata
\tablecomments{The simulation uses $N_{\rm sim}=100{,}000$ synthetic realizations, a 3.5 km s$^{-1}$ illustrative spectroscopic broadening floor, an assumed unresolved-binary fraction of 0.25 with a multiplicative $v\sin i$ enhancement of 1.15--1.30, and an illustrative multiplicative $V_{\rm eq}$ factor of 0.90--1.00. These values are not optimized to reproduce the observed 40.38\% boundary-exceedance fraction; the purpose of the experiment is to quantify sensitivity to plausible classes of systematic effects.}
\end{deluxetable}

To assess global consistency across the full dataset 
($N_{\rm Gold} = 834$, $N_{\rm Silver} = 993$), we aggregated all 
clusters onto a common color--velocity plane 
(Figure~\ref{fig:global_comparison}). As summarized in 
Table~\ref{tab:velocity_statistics}, the smoothed trends correlate 
strongly across both the full overlap region 
($-0.21 \le (G_{\rm BP}-G_{\rm RP})_0 \le 3.79$; $r = 0.7795$, 
$p < 0.0001$), which spans the Kraft break, and the late-type 
magnetic-braking regime ($0.40 \le (G_{\rm BP}-G_{\rm RP})_0 \le 3.79$; 
$r = 0.5572$, $p = 0.0163$). Here, $(G_{\rm BP}-G_{\rm RP})_0$ serves 
as an observational comparison coordinate rather than a universal mass 
proxy across ages; physically, the Kraft break reflects the 
effective-temperature and spectral-type transition near F4--F5 
($T_{\rm eff} \simeq 6450$--$6650$~K; 
\citealt{1967ApJ...150..551K,2024AAS...24320508B}) where outer 
convective envelopes thin and magnetic braking weakens. Combined with 
the cluster-level and 52-star validations above, this agreement 
confirms that our dual-diagnostic framework reliably recovers global 
stellar spin-down while attributing residual morphological differences 
to projection, sample coverage, and diagnostic-specific limits. 
Recent spectroscopic studies of massive stars further
highlight that the rotational-velocity distributions
of early-type populations need not be universal.
\citet{2026A&A...706A..59G} reported a pronounced
deficit of very rapid O-type rotators in Cygnus OB2
relative to other massive-star populations, emphasizing
the possible roles of binary-interaction histories,
dynamical evolution, and star-forming environments.
Although their O-star sample differs from the stellar
types represented in our Gold Group, this result
illustrates why the high-velocity distributions
of early-type stars should not be interpreted
exclusively in terms of age-dependent magnetic braking.

Across the Silver Group, constructing $V_{\rm eq}$ directly 
from photometric rotation periods circumvents the $\sin i$ projection 
ambiguity inherent in $v\sin i$, establishing a projection-independent 
baseline comparable to large \textit{Kepler} field surveys 
\citep{2014ApJS..211...24M}. The progressive contraction of the composite $V_{\mathrm{eq}}$ envelopes with cluster age (as traced across Figures~\ref{fig:silver_group_cmds}, \ref{fig:prot_bprp_gumus}, and~\ref{fig:metallicity_test}a) follows classical Skumanich spin-down ($v \propto t^{-1/2}$; \citealt{1972ApJ...171..565S}) and aligns with recent open-cluster benchmarks \citep{2026A&A...706A.131F}. The broad velocity dispersion 
observed in young and intermediate-age clusters (e.g., NGC~2264, 
NGC~3766, and the Pleiades) reflects variations in early star--disk 
coupling lifetimes rather than binarity alone 
\citep{2025arXiv251112496M,2024MNRAS.532.1547C}, together with complex 
magnetic topologies in the cool-dwarf regime 
\citep{2012ApJ...746...23M}, before magnetized-wind braking drives older 
populations (such as Praesepe and the Hyades) onto a tight convergent 
sequence \citep{2017yCat..17950161D}.

\subsection{Influence of Metallicity on Rotational Evolution}

To investigate gyrochronological relations, we first examined the directly observable $P_{\rm rot}$ sequences of the Silver Group (Figure~\ref{fig:prot_bprp_gumus}). Within these sequences, the metal-rich cluster Praesepe ($[\mathrm{Fe/H}] = +0.14$~dex; age $\sim 750$~Myr) and the solar-metallicity cluster NGC~6811 ($[\mathrm{Fe/H}] = 0.00$~dex; age $\sim 1$~Gyr) show a notable partial overlap. Although this morphology initially suggests that enhanced metallicity might accelerate rotational braking, this comparison alone cannot isolate chemical composition from age evolution or from the temporary epoch of stalled spin-down reported for NGC~6811 \citep{2019ApJ...879...49C, Santos2025NGC6811}. We therefore treat this overlap as motivation for a quantitative fixed-color test rather than direct evidence for metallicity-dependent braking.

\begin{figure*}[ht!]
\centering
\includegraphics[width=\textwidth]{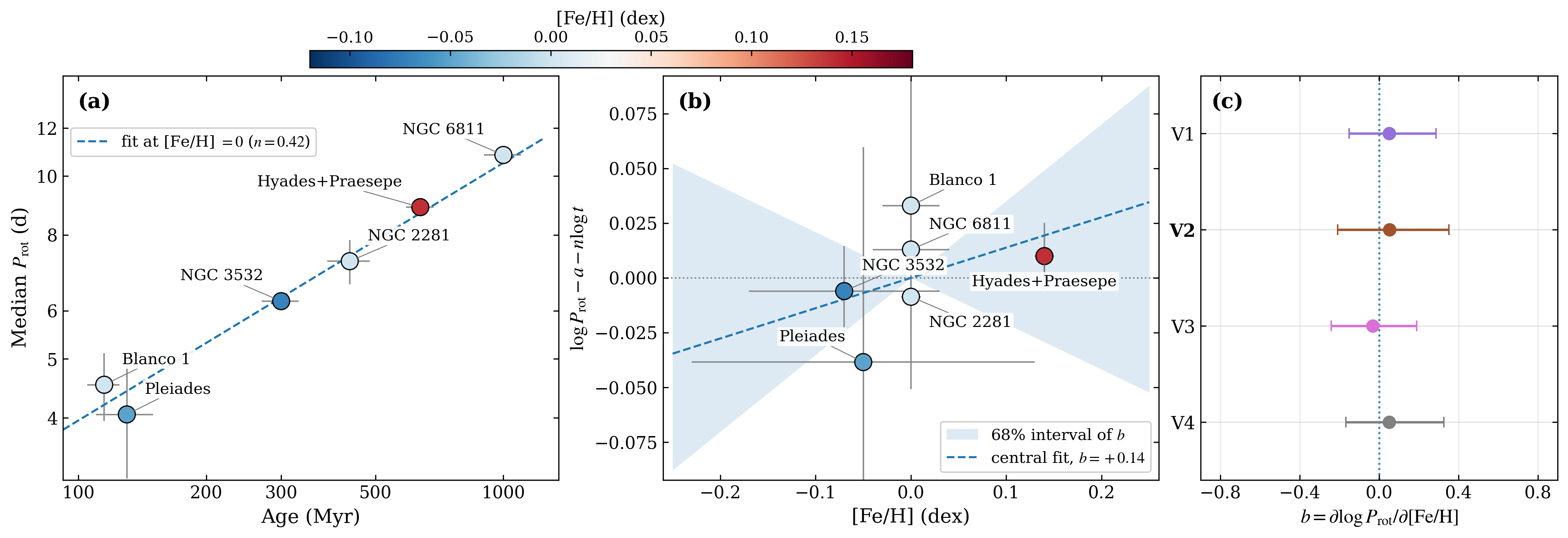}

\caption{
Direct test of the metallicity dependence of stellar
rotation periods in the Silver Group, restricted to
the intrinsic Gaia color interval
$0.75 \leq (G_{\rm BP}-G_{\rm RP})_0 \leq 1.05$.
(a) Median rotation period as a function of cluster
age for the primary V2 analysis, in which Hyades
and Praesepe are combined into a single
cluster-summary point. Symbol colors represent
cluster metallicity, and the dashed curve shows
the fitted age dependence at
$[\mathrm{Fe/H}]=0$ ($n=0.42$).
(b) Age-adjusted rotation-period residuals versus
cluster metallicity. The dashed line represents
the central regression slope
($b_{\rm central}=+0.143$) in the relation
$\log P_{\rm rot}=a+n\log t+b[\mathrm{Fe/H}]$.
The shaded region is derived from the
16th--84th percentiles of the Monte Carlo
distribution of the metallicity coefficient $b$,
illustrating uncertainty in the slope alone.
(c) Monte Carlo estimates of $b$ for four
pre-specified analysis variants: V1, all eligible
clusters with $n$ free; V2, Hyades and Praesepe
combined with $n$ free; V3, all eligible clusters
with $n=0.5$ fixed; and V4, clusters aged
$\geq300$~Myr with $n$ free.
Points represent the Monte Carlo medians,
and error bars show the 16th--84th percentile
intervals. The vertical dotted line denotes
$b=0$. All variants are consistent with
zero metallicity dependence within their
uncertainties (Table~\ref{tab:metallicity_robustness}).
}
\label{fig:metallicity_test}

\end{figure*}

To test for a metallicity effect more quantitatively, we 
restricted the Silver Group sample to F/G dwarfs within the fixed color 
interval $0.75 \leq (G_{\rm BP}-G_{\rm RP})_0 \leq 1.05$~mag, minimizing 
stellar-mass variations and avoiding the cooler regime where spin-down 
stalling becomes prominent. We fitted the relation
\[
\log P_{\rm rot} = a + n\log t + b[\mathrm{Fe/H}],
\]
where $n$ and $b$ parameterize the age and metallicity dependencies at 
fixed color, respectively. In our baseline cluster-summary regression 
(designated V2 in Table~\ref{tab:metallicity_robustness}, in which the 
Hyades and Praesepe are combined to avoid overweighting their shared 
$[\mathrm{Fe/H}] = +0.14$~dex), we obtain an age exponent of $n = 0.424$ 
and a central metallicity coefficient of $b = +0.143$. However, 
propagating uncertainties in cluster age, $[\mathrm{Fe/H}]$, and median 
$P_{\rm rot}$ via Monte Carlo resampling yields 
$b = +0.057^{+0.292}_{-0.266}$, with a 95\% confidence interval of 
$-0.78 < b < +0.92$. As shown in Figure~\ref{fig:metallicity_test} and 
summarized in Table~\ref{tab:metallicity_robustness}, median rotation 
periods are governed primarily by age 
(Figure~\ref{fig:metallicity_test}a), the age-detrended residuals show no 
monotonic displacement with $[\mathrm{Fe/H}]$ beyond observational 
uncertainties (Figure~\ref{fig:metallicity_test}b), and all four 
robustness tests remain statistically consistent with $b = 0$ 
(Figure~\ref{fig:metallicity_test}c).

For a metallicity difference of $\Delta[\mathrm{Fe/H}] = 0.14$~dex 
(comparable to Praesepe versus NGC~6811), the baseline V2 coefficient 
implies only a modest shift in $P_{\rm rot}$, while the 84th-percentile 
bound permits a change of $\sim 12\%$. Thus, the present cluster sample 
does not yield a statistically significant detection of a metallicity 
dependence at fixed age and color. This null result does not rule out a 
physical metallicity effect: stellar evolution and angular-momentum-loss 
models predict that higher metallicity increases radiative opacity and 
deepens convective envelopes, potentially enhancing magnetized-wind 
braking \citep{2015ApJ...799L..23M,2019A&A...631A..77A}. Rather, the 
limited number of independent clusters, the narrow $[\mathrm{Fe/H}]$ 
baseline, and typical metallicity uncertainties and zero-point offsets of 
$\sim 0.1$~dex place any weak-to-moderate secondary metallicity dependence 
below the statistical sensitivity of our dataset.

In contrast, the hotter stars of the Gold Group, characterized 
via spectroscopic $v\sin i$ measurements, occupy a fundamentally 
different structural regime. The Gold Group is dominated by stars with 
$(G_{\rm BP}-G_{\rm RP})_0 < 0.5$~mag 
(see Figure~\ref{toplualtin}), 
which lack the deep outer convective envelopes required to sustain 
solar-like magnetic dynamos and wind braking. Consistent with this 
structural expectation, a preliminary comparison of age-normalized 
rotational velocities ($\langle v\sin i \rangle_{\rm norm}$) against 
$[\mathrm{Fe/H}]$ in the Gold Group reveals no statistically significant 
correlation ($r = -0.030$, $p = 0.929$), indicating that rotational 
variations in this early-type regime are governed primarily by initial 
conditions and envelope structure rather than metallicity. We 
therefore refrain from assigning a metallicity-driven rotational scaling 
to the Gold Group and restrict our quantitative metallicity constraints 
to the late-type Silver Group sample analyzed in 
Figure~\ref{fig:metallicity_test} and 
Table~\ref{tab:metallicity_robustness}.

\section{Conclusions}
\label{sec:conc}

In this study, we presented a unified, dual-diagnostic framework to 
investigate stellar rotational evolution across 20 OCs spanning ages from 
$\sim 5$~Myr to 2.5~Gyr and literature metallicities from $-0.47$ to 
$+0.14$~dex. By combining spectroscopic $v\sin i$ measurements (Gold Group) 
with photometrically derived equatorial velocities $V_{\rm eq}$ (Silver Group), 
we placed velocity- and period-based rotational diagnostics on a common, 
self-consistent observational scale.

Cross-validation across the benchmark clusters demonstrates that the 
photometric $V_{\rm eq}$ pipeline reliably recovers population-level 
rotational properties. In the intermediate-color regime, the median ratios 
$\langle v\sin i\rangle / \langle V_{\rm eq}\rangle$ in Blanco~1 (0.798) 
and Praesepe (0.791) closely match the isotropic projection expectation 
$\langle\sin i\rangle = \pi/4 \approx 0.785$. On a star-by-star basis across 
the 52 overlapping stars, although 21 stars (40.38\%) have central values 
exceeding $v\sin i = V_{\rm eq}$, only 14 (26.92\%), 12 (23.08\%), and 
7 (13.46\%) exceed the physical boundary at more than $1\sigma$, $2\sigma$, 
and $3\sigma$, respectively. Forward Monte Carlo analysis confirm 
that such apparent boundary exceedances can arise naturally from measurement 
uncertainties combined with unresolved spectroscopic binaries, high-latitude 
spot modulation, spectroscopic resolution floors, and magnetic radius 
inflation in active cool dwarfs.

Across the combined cluster sample, rotational evolution is governed 
primarily by stellar age and internal envelope structure. Early-type stars 
blueward of the Kraft break ($(G_{\rm BP}-G_{\rm RP})_0 \lesssim 0.5$~mag) 
retain rapid rotation across cluster ages due to their thin convective 
envelopes, whereas late-type stars undergo progressive magnetized-wind 
spin-down from broad pre-main-sequence and young-cluster dispersion 
($\sim 5$--20~Myr) onto tight convergent sequences at $\gtrsim 100$~Myr, 
interrupted by temporary spin-down stalling in NGC~6811 ($\sim 1$~Gyr). 
To test quantitatively for a chemical-composition effect, we modeled 
$\log P_{\rm rot} = a + n\log t + b\,\mathrm{[Fe/H]}$ for F/G dwarfs within 
$0.75 \le (G_{\rm BP}-G_{\rm RP})_0 \le 1.05$~mag. Our primary Monte Carlo 
analysis yields $b = +0.057^{+0.292}_{-0.266}$ (95\% interval $[-0.78, +0.92]$), 
and all four robustness variants remain statistically consistent with $b = 0$. 
Similarly, age-normalized $v\sin i$ values in the early-type Gold Group show 
no correlation with $\mathrm{[Fe/H]}$ ($r = -0.030$, $p = 0.929$). While 
theoretical models predict that higher metallicity deepens convective 
envelopes and may modestly enhance magnetic braking, any secondary 
metallicity dependence lies below the detection threshold of our current 
cluster sample given the limited number of independent clusters, narrow 
core metallicity range ($-0.15 \le \mathrm{[Fe/H]} \le +0.14$~dex), and 
typical $\sim 0.1$~dex abundance uncertainties.

Looking forward, expanding precise rotation-period and spectroscopic 
measurements across a wider metallicity baseline—particularly for metal-poor 
and super-solar open clusters—using \textit{Gaia}~DR4, the Vera C. Rubin 
Observatory (LSST), and high-resolution multi-object spectroscopy will be 
essential for isolating weak metallicity effects from age and spin-down 
stalling in empirical gyrochronology.

\begin{deluxetable*}{lccccc}
\tablecaption{
Robustness tests for the metallicity coefficient $b$ in the relation 
$\log P_{\rm rot}=a+n\log t+b[\mathrm{Fe/H}]$, using median rotation 
periods of F/G dwarfs with 
$0.75 \leq (G_{\rm BP}-G_{\rm RP})_0 \leq 1.05$. 
The Monte Carlo analysis propagates uncertainties in cluster age, 
metallicity, and median rotation period and includes bootstrap 
resampling over clusters. V2 is adopted as the primary analysis. 
All four pre-specified variants yield metallicity coefficients 
consistent with $b=0$.
\label{tab:metallicity_robustness}
}

\tablewidth{0pt}
\tabletypesize{\small}

\tablehead{
\colhead{Variant} &
\colhead{$N_{\rm cl}$} &
\colhead{$n$} &
\colhead{$b_{\rm central}$} &
\colhead{$b_{\rm MC}$ (68\%)} &
\colhead{95\% interval}
}

\startdata
V1: all eligible clusters
& 7 & 0.421 & +0.086
& $+0.054^{+0.237}_{-0.214}$
& $[-0.536,\,+0.703]$ \\
V2: Hyades+Praesepe combined
& 6 & 0.424 & +0.143
& $+0.057^{+0.292}_{-0.266}$
& $[-0.783,\,+0.919]$ \\
V3: fixed $n=0.5$
& 7 & 0.500 & $-0.106$
& $-0.035^{+0.224}_{-0.214}$
& $[-0.568,\,+0.514]$ \\
V4: age $\geq300$ Myr
& 5 & 0.450 & +0.003
& $+0.053^{+0.276}_{-0.226}$
& $[-0.638,\,+0.957]$ \\
\enddata

\tablecomments{
For V1, V2, and V4, $n$ is the central fitted age exponent; for V3 it 
is fixed at 0.5. The quoted $b_{\rm MC}$ values are the medians of 
20,000 Monte Carlo realizations, with uncertainties corresponding to 
the 16th and 84th percentiles. The final column gives the 
2.5th--97.5th percentile interval. Positive $b$ corresponds to longer 
rotation periods at higher metallicity at fixed age and color.
}
\end{deluxetable*}

\section{Software and third party data repository citations}
\label{sec:cite}

This research made use of the following software 
packages and data repositories to investigate stellar 
rotation in 20 OCs. Cluster membership probabilities 
were determined using the \texttt{pyUPMASK} algorithm 
\citep{2021ascl.soft01016P}, following the probabilistic 
methodology detailed in \citet{AkkayaOralhan2024}. 
Stellar physical parameters, including ($R$) and 
effective temperatures, were derived by fitting 
theoretical isochrones from the PARSEC library \citep
{2022AAA...665A.126N} to the observational data. 
High-precision astrometric and photometric data were 
sourced from the \textit{Gaia} Data Release 3 (DR3) 
\citep{2021AAA...649A...1G}. All data processing, 
calculations, and analysis were performed using the 
Python programming language, specifically utilizing the 
\texttt{Astropy} package for astronomical computations 
\citep{2013A&A...558A..33A, 2018AJ....156..123A}. The 
analysis pipeline developed for this study, including 
isochrone matching, equatorial velocity derivation, and 
statistical validation, is publicly available at \url
{https://github.com/UstAhmet38/open-cluster-veq-derivation}. 
Furthermore, the complete catalog of derived stellar parameters, 
including the theoretical $V_{\rm eq}$ and 
their uncertainties, is available in a machine-readable format 
at the CDS via anonymous ftp to \url{cdsarc.u-strasbg.fr} (130.79.128.5) 
or via \url{https://cdsarc.cds.unistra.fr/viz-bin/cat/J/PASP}.

\begin{acknowledgments}
The authors wish to express their sincere gratitude to 
A. R. G. Santos for her invaluable assistance in 
providing and compiling the membership and rotation data 
for the NGC 6811 cluster, which significantly 
contributed to the analysis presented in this study 
\citep{Santos2025NGC6811}. We are indebted to 
Seyfullah Altunok for his assistance in reviewing and 
refining the language of the manuscript. This research 
was supported by the Scientific Research Projects 
Coordination Unit of Erciyes University (BAP) under 
project number 14502. This work is based on the Master's 
thesis of A. Usta, conducted at Erciyes University.

\end{acknowledgments}

\begin{contribution}
Usta Ahmet: Conceptualization, 
Methodology, Software, Formal Analysis, 
Data Curation, Writing – Original Draft, 
Visualization.
Kayhan Cenk: Supervision, 
Conceptualization, Writing – Review \& Editing, 
Funding Acquisition.
Inci Akkaya Oralhan: Writing – 
Review \& Editing, Validation, Funding Acquisition.
\end{contribution}

\facilities{Gaia}

\software{astropy \citep{2013A&A...558A..33A, 
2018AJ....156..123A}, 
pyUPMASK \citep{2021ascl.soft01016P}, 
PARSEC \citep{2022AAA...665A.126N},
NumPy, SciPy, Matplotlib, pandas}

\clearpage

\appendix
\setcounter{figure}{0}
\setcounter{table}{0}
\renewcommand{\thefigure}{A\arabic{figure}}
\renewcommand{\thetable}{A\arabic{table}}

\section{Supplementary Cross-Diagnostic Validation}

This Appendix provides supplementary cluster-level statistical comparisons supporting the cross-validation of the spectroscopic $v\sin i$ and photometrically derived $V_{\rm eq}$ rotational diagnostics discussed in Section~3.3.

\begin{figure}[htbp]
\centering
\includegraphics[width=\textwidth]{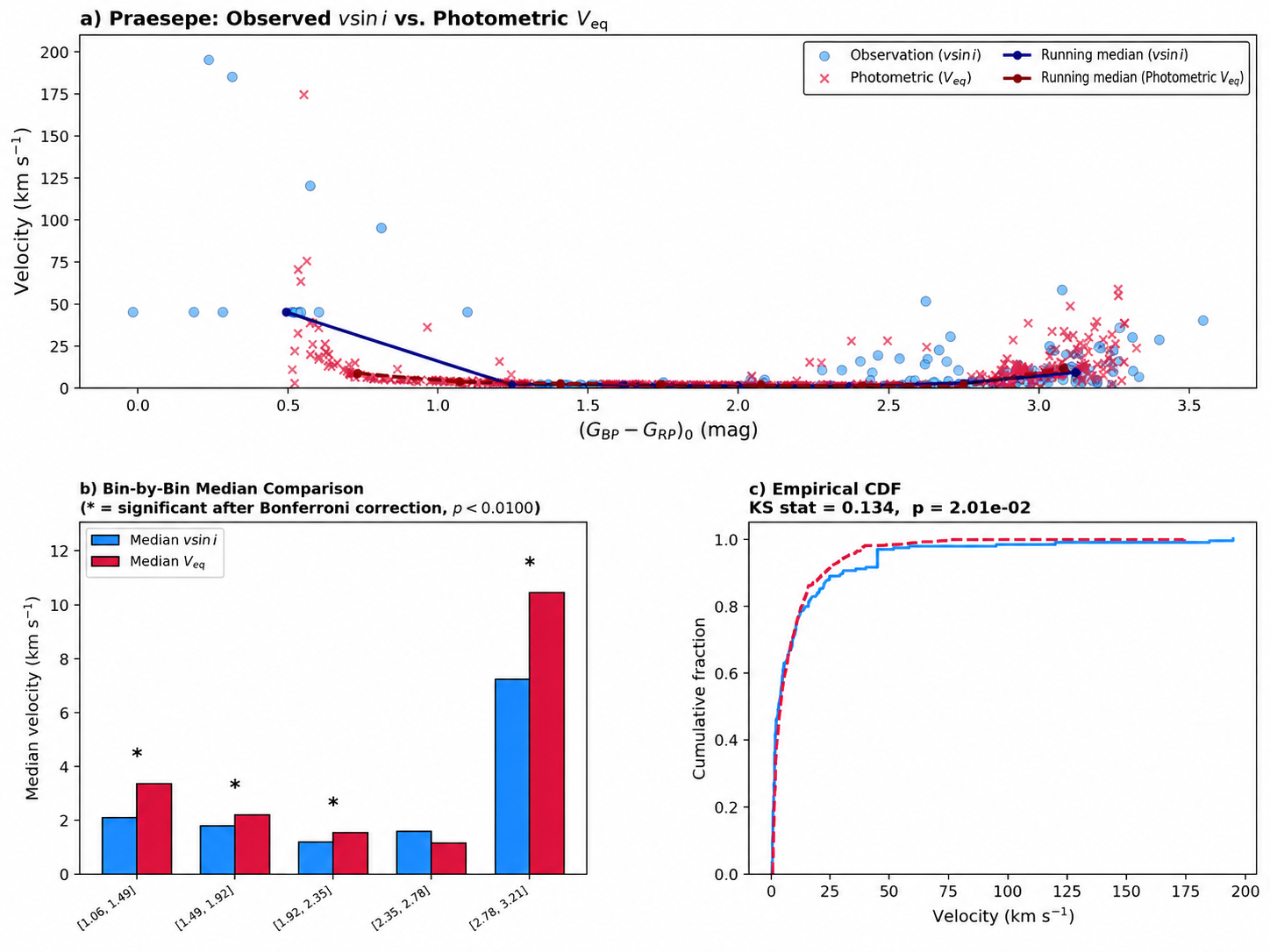}
\caption{
Cluster-level statistical comparison of the spectroscopic projected
rotational velocities ($v\sin i$) and the photometrically derived
equatorial velocities ($V_{\rm eq}$) for Praesepe (M44).
Panel (a) shows both velocity distributions as a function of the
de-reddened color index $(G_{\rm BP}-G_{\rm RP})_0$, together with
running medians for the two diagnostics.
Panel (b) presents the bin-by-bin median velocity comparison.
Asterisks identify color intervals for which the difference between
the two samples remains statistically significant after the
cluster-specific Bonferroni correction ($p<0.0100$).
Panel (c) shows the empirical cumulative distribution functions
(CDFs) of the two velocity samples; the two-sample
Kolmogorov--Smirnov test gives $D=0.134$ and
$p=2.01\times10^{-2}$.
Because $v\sin i$ is a projected quantity whereas $V_{\rm eq}$
represents the equatorial velocity, identical distributions are not
expected a priori. The CDF and bin-wise tests are therefore used to
quantify the distributional differences between the two independent
rotational diagnostics rather than to require one-to-one equality.
}
\label{fig:praesepe_cluster_validation}
\end{figure}

Table~\ref{tab:unified_vsini_veq_bins} summarizes the bin-by-bin Mann--Whitney $U$-test comparisons across dereddened color intervals for Blanco~1, the Pleiades, and Praesepe, and Figure~\ref{fig:praesepe_cluster_validation} illustrates the full cluster-level velocity distributions, running medians, binned median comparisons, and empirical cumulative distribution functions for Praesepe, the benchmark cluster with the largest overlapping sample. Because $v\sin i$ is geometrically projected whereas $V_{\rm eq}$ represents the equatorial velocity, identical bin medians or distributions are not expected a priori; these comparisons quantify localized distributional differences across the common color domains rather than requiring one-to-one equality.

\begin{table}[ht!]
\centering
\caption{Cluster-level bin-by-bin comparison of the median spectroscopic 
projected rotational velocities ($v\sin i$; Gold Group) and the 
photometrically derived equatorial velocities ($V_{\rm eq}$; Silver Group) 
for Blanco~1, the Pleiades, and Praesepe. 
$N_{\rm obs}$ and $N_{V_{\rm eq}}$ denote the numbers of stars 
contributing to the spectroscopic and photometric samples, respectively. 
The final column gives the two-sided Mann--Whitney $U$-test $p$-value for 
each dereddened color bin. Asterisks indicate differences that remain 
statistically significant after applying the cluster-specific Bonferroni 
correction. Because $v\sin i$ is a projected velocity whereas 
$V_{\rm eq}$ represents the equatorial velocity, identical bin medians 
are not expected a priori; the tests therefore quantify localized 
differences between the two observational diagnostics.}
\label{tab:unified_vsini_veq_bins}

\resizebox{\textwidth}{!}{
\begin{tabular}{lccccc}
\hline\hline
$(G_{\rm BP}-G_{\rm RP})_0$ &
$N_{\rm obs}$ &
$N_{V_{\rm eq}}$ &
Median $v\sin i$ &
Median $V_{\rm eq}$ &
$p$-value \\
(mag) &
&
&
(km s$^{-1}$) &
(km s$^{-1}$) &
\\
\hline

\multicolumn{6}{l}{Blanco~1} \\
$[0.55,\,0.83]$ & 46 & 14 & 9.0 & 16.3 &
$6.66\times10^{-3}$\textsuperscript{*} \\
$[0.83,\,1.12]$ & 47 & 19 & 5.0 & 7.8 &
$1.61\times10^{-2}$\textsuperscript{*} \\
$[1.12,\,1.41]$ & 8 & 5 & 6.3 & 4.8 &
$0.420$ \\
\hline

\multicolumn{6}{l}{Pleiades} \\
$[0.44,\,0.64]$ & 9 & 7 & 40.0 & 35.0 &
$1.00$ \\
$[0.64,\,0.83]$ & 31 & 9 & 16.4 & 17.2 &
$8.71\times10^{-1}$ \\
$[0.83,\,1.03]$ & 27 & 10 & 6.3 & 9.8 &
$1.28\times10^{-1}$ \\
$[1.03,\,1.22]$ & 15 & 9 & 5.9 & 4.7 &
$2.57\times10^{-1}$ \\
$[1.22,\,1.42]$ & 12 & 7 & 6.0 & 4.4 &
$2.54\times10^{-1}$ \\
$[1.42,\,1.62]$ & 3 & 6 & 16.0 & 52.2 &
$7.14\times10^{-1}$ \\
\hline

\multicolumn{6}{l}{Praesepe} \\
$[1.06,\,1.49]$ & 11 & 30 & 2.1 & 3.4 &
$1.38\times10^{-4}$\textsuperscript{*} \\
$[1.49,\,1.92]$ & 18 & 37 & 1.8 & 2.2 &
$2.47\times10^{-6}$\textsuperscript{*} \\
$[1.92,\,2.35]$ & 29 & 59 & 1.2 & 1.5 &
$3.64\times10^{-4}$\textsuperscript{*} \\
$[2.35,\,2.78]$ & 47 & 48 & 1.6 & 1.1 &
$0.200$ \\
$[2.78,\,3.21]$ & 60 & 100 & 7.2 & 10.5 &
$7.59\times10^{-3}$\textsuperscript{*} \\
\hline\hline
\end{tabular}
}

\vspace{2mm}
\begin{minipage}{0.97\textwidth}
\footnotesize
\textsuperscript{*}Statistically significant after Bonferroni correction 
for multiple comparisons within each cluster. The adopted corrected 
thresholds are $p < 0.0167$ for Blanco~1, $p < 0.0083$ for the Pleiades, 
and $p < 0.0100$ for Praesepe.
\end{minipage}

\end{table}

\clearpage

\bibliography{PASPsample701}{}
\bibliographystyle{aasjournal}

\end{document}